\documentclass[preprint,12pt]{elsarticle}
\usepackage{graphicx} 
\usepackage{amsmath, amssymb, amsthm}
\usepackage{enumitem}
\usepackage[margin=1.0in]{geometry} 
\usepackage{xcolor}
\usepackage{booktabs}
\usepackage{float}
\usepackage{hyperref}

\let\cite\citep

\newtheorem{proposition}{Proposition}
\theoremstyle{remark}

\newcommand{\polylog}{\operatorname{polylog}}

\newtheorem{definition}{Definition}

\journal{Journal of Computational Physics}

\begin{document}

\begin{frontmatter}

\title{Quantum Finite Element Method for the 3D Heterogeneous Poisson Equation Applied to Fracture Flow}

\author[lanl]{John Kath\corref{cor1}}
\ead{johnkath@lanl.gov}
\cortext[cor1]{Corresponding author}

\author[lanl,lmu]{Austin Pechan}

\author[lanl]{Daniel O'Malley}

\affiliation[lanl]{organization={Los Alamos National Laboratory, EES-16},
            city={Los Alamos},
            state={NM},
            postcode={87545},
            country={USA}}

\affiliation[lmu]{organization={Ludwig-Maximilians-Universit\"at M\"unchen \& MCQST},
            city={Munich},
            country={Germany}}

\begin{abstract}
Predicting flow in fractured geologic networks requires resolving fracture structures across many length scales, because large fractures enable large fluid fluxes while small and intermediate fractures can alter connected pathways and strongly affect quantities of interest (QoI) such as percolation thresholds, leakage risk and effective permeability. These multiscale discretizations lead to large, ill-conditioned linear systems that are difficult to solve with classical methods at the resolutions needed for high fidelity hydrological modeling. Quantum linear system algorithms open a promising avenue to more scalable simulation, but their advantage depends critically on effective quantum preconditioning. In this work, we study a Bramble–Pasciak–Xu (BPX) frame quantum preconditioner for the 3D heterogeneous Poisson equation with fractal fracture permeability coefficients. For high contrast coefficients, combining a finite element method with a quantum adapted BPX preconditioner reduces the system size dependence of the quantum solver conditioning from \(O(N^{1/3})\) to \(O(\log N)\), enabling a potential exponential improvement in the linear system solve complexity. We compare preconditioned and unconditioned quantum singular value transformation (QSVT) approaches, demonstrating that preconditioning substantially reduces the mesh dependent QSVT step count, while high coefficient contrast remains a key obstacle for resource efficient quantum simulation of highly heterogeneous fracture networks.
\end{abstract}

\begin{keyword}
quantum linear system algorithms \sep
finite element method \sep
BPX preconditioner \sep
quantum singular value transformation \sep
block encoding \sep
heterogeneous diffusion \sep
fracture flow
\end{keyword}

\end{frontmatter}

\section{Introduction}

Subsurface flow through geologic fracture networks is a major computational challenge with applications in contaminant transport, hydrocarbon extraction and \(\mathrm{CO}_2\) sequestration \cite{SweeneyEtAl2023Multiscale}. Accurate simulation requires resolving fracture features across many length scales, since large fractures often produce large fluxes while small and intermediate fractures can strongly influence network connectivity, percolation thresholds, effective permeability and pressure diffusion \cite{MaillotEtAl2016,AndresDentzCuetoFelgueroso2024}. In three dimensions, representing these multiscale features requires fine spatial discretizations, producing large sparse linear systems whose dimension grows rapidly with mesh refinement. As a result, high fidelity subsurface flow simulations can become prohibitively expensive for classical approaches, particularly when many forward solves are required for uncertainty quantification (UQ) or sensitivity analysis.

Quantum linear system (QLS) algorithms offer a potential avenue to overcome this scalability barrier by solving large discretized linear systems with complexity and resource requirements that can depend polylogarithmically on the system size (i.e., the logarithm of the system size to some power) \(N\) \cite{MoralesEtAl2026QLS}. In contrast, state-of-the-art classical approaches typically have runtime requirements that grow at least linearly with \(N\), making fine scale hydrological simulations increasingly expensive as the mesh is refined \cite{LeleuxEtAl2025Multigrid}. In the quantum linear system problem (QLSP), the right hand side of the discrete linear system is prepared as a quantum state and the system matrix is accessed through a block encoding (BE). Of particular importance, quantum circuits can directly implement only unitary transformations. System matrices are generally not unitary. Therefore, a block encoding is often used to embed the scaled system matrix as a sub-block of a larger unitary operator. The solver then produces a quantum state proportional to the normalized solution, rather than explicitly outputting all entries of the solution vector. Since this solution state is exponentially large and cannot be written down classically, geophysical quantities of interest (QoI) such as average pressure or effective permeability must be computed directly from the state \cite{HarrowHassidimLloyd2009}. It is important to note that measuring every component of the solution would remove the potential quantum advantage. Moreover, algorithmic and problem specific constraints must be carefully navigated to avoid negating this advantage \cite{HendersonEtAl2024FinePrint}. The efficiency of QLS algorithms depends strongly on the condition number, which quantifies the numerical sensitivity of a linear system, of the encoded operator. This makes ill-conditioned finite element systems a fundamental obstacle for quantum algorithms applied to partial differential equations (PDEs) \cite{ChildsKothariSomma2017,MontanaroPallister2016}.

Preconditioning (which reduces the condition number of a linear system, making a badly conditioned problem easier and faster to solve) is crucial for making QLS methods practical for groundwater flow applications. At the same time, quantum preconditioning introduces challenges not present in the classical setting. Classical preconditioners cannot be inserted naively through matrix products onto quantum computers because quantum operations must be implemented by unitary transformations. Direct multiplication of the block encoded system matrix by the block encoded preconditioner produces substantial subnormalization or amplitude loss of the quantum state, requiring costly amplitude amplification that diminishes the intended speedup \cite{Pechan2026BlockEncoding,LapworthSunderhauf2025}.



Motivated by these constraints, the remainder of this paper is organized as follows. In Section~\ref{sec:methods} (Methods), building on the finite element framework of \citet{DeimlPeterseim2024QuantumFEM}, we develop a BPX frame quantum preconditioner for the 3D heterogeneous Poisson equation with fractal fracture permeability coefficients, introducing the associated block encodings, coefficient oracle, subnormalization and heterogeneous preconditioned quantum circuit. In Section~\ref{sec:results} (Results), leveraging this framework, we compare preconditioned and unconditioned QLSPs, assess the feasibility of the heterogeneous circuit under current noisy quantum hardware and analyze quantum linear solver complexity and cost limitations arising from coefficient contrast and block encoding subnormalization relative to classical methods.

\section{Methods}
\label{sec:methods}

We begin this section by exploring geophysical problems where representing fracture lengths at many scales is essential for accurate modeling. This underscores the need for efficient quantum linear solvers (QLS) and specifically effective quantum preconditioners, to address fracture scales beyond the reach of classical methods. Next, key definitions are introduced relevant to quantum linear system algorithms, including block encoding and the subnormalization factor, along with a discussion of the coefficient oracle. We also review several central results from \citet{DeimlPeterseim2024QuantumFEM}, with particular emphasis on the decomposition of the unconditioned and precondition system operators, subnormalization arising from the block encoding of the preconditioned system and the resulting coefficient dependent effective conditioning. For scalar diffusion coefficients, we additionally prove norm and subnormalization bounds (Section~\ref{sec:scalar_bounds}) that remove the explicit coefficient contrast factor from the subnormalization of the unconditioned and preconditioned block encodings. Finally, we develop a block encoding of the optimized quantum circuit for the heterogeneous preconditioner.

\subsection{Numerical Models for Subsurface Flow}\label{sec:nmfs}


Single phase groundwater flow, neglecting gravitational effects, is modeled by Darcy's law combined with conservation of mass
\begin{equation}\label{eqn:ssd_pde}  
-\nabla \cdot (A \nabla u) = f
\end{equation}
where \(A=\mathbf K/\mu_0\) (in \(\mathrm{m}^2/(\mathrm{Pa}\cdot\mathrm{s})\)) represents the permeability tensor \(\mathbf K\) scaled by the constant dynamic viscosity \(\mu_0\), \(u\) (in \(\mathrm{Pa}\)) the pressure, and \(f\) (in \(1/s\)) the fluid source/sink term. The volumetric flux is given by \(\mathbf q=-A\nabla u\) (in \(\mathrm{m}^3/(\mathrm{m}^2\cdot\mathrm{s})\)) and its divergence gives the volumetric source/sink rate per unit bulk volume, \(f=\nabla\cdot\mathbf q\) (in \(\mathrm{s}^{-1}\)). Each quantity—\(A\), \(u\), and \(f\)—varies over the three dimensional spatial domain \(D\). Homogeneous Dirichlet boundary conditions are imposed for this research, such that \(u=0\) on \(\partial D\). The viscosity scaled permeability tensor is referred to simply as the permeability tensor or the permeability coefficient going forward. We use coefficient heterogeneity to describe the spatial variability of permeability. Coefficient contrast denotes the ratio of the maximum to minimum permeability values. In heterogeneous fracture networks, the permeability coefficient \(A\) differs markedly between the underlying rock matrix, where it is close to zero and the fractures, where it is orders of magnitude larger. Solving the partial differential equation \eqref{eqn:ssd_pde} produces the pressure field \(u\). The resulting pressure gradient allows for computing hydrological quantities of interest (QoI) such as effective permeability or average pressure in a region or leakage risk.

\begin{figure}[htb]
  \centering
  \includegraphics[width=0.85\textwidth]{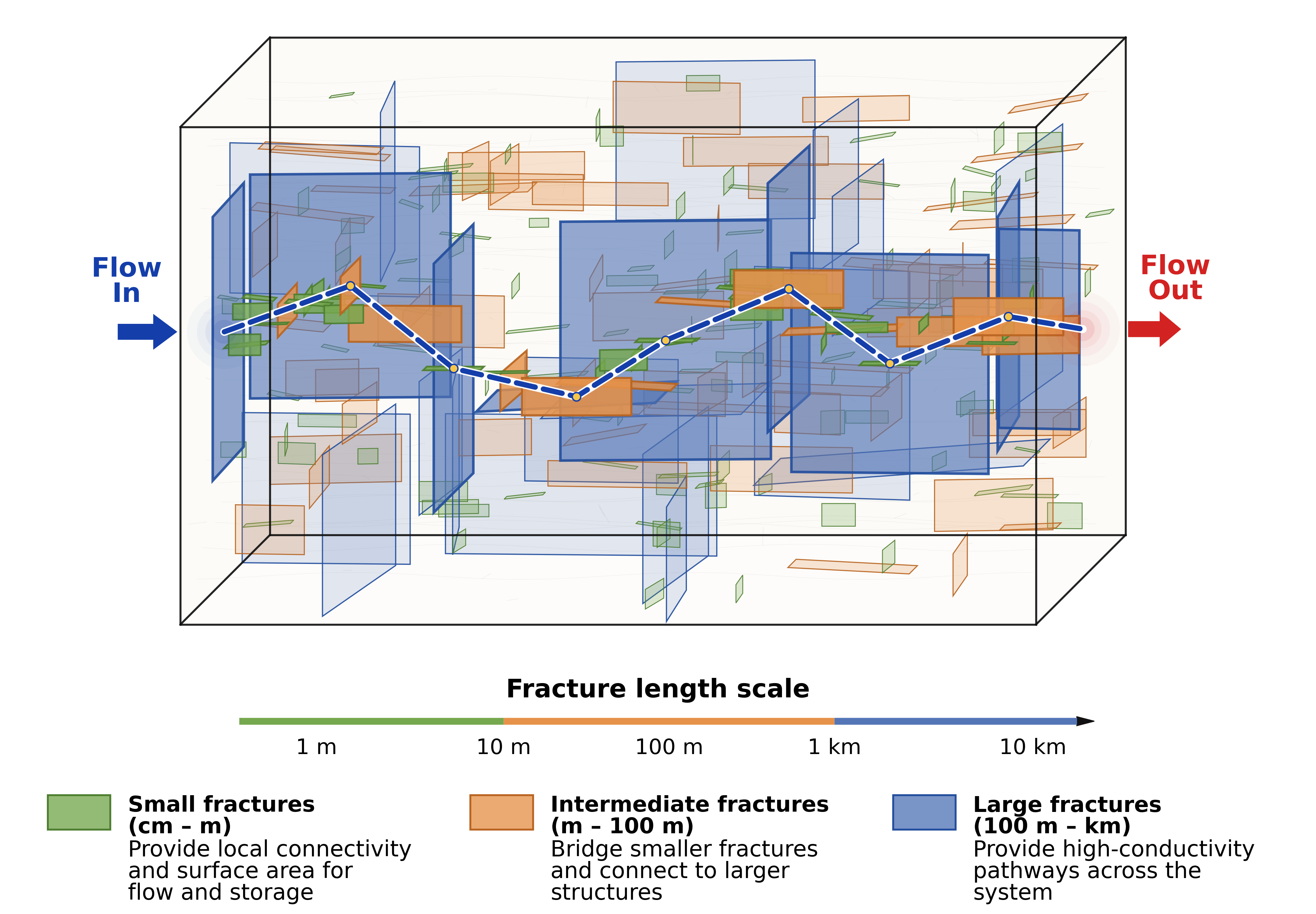}
  \caption{\textbf{3D multiscale fracture network controlling effective permeability:} \textit{Small fractures} provide local connectivity and abundant fracture surface area that promotes fluid exchange and storage, \textit{intermediate fractures} bridge smaller fractures and connect them to larger structures and \textit{large fractures} form high-conductivity pathways across the system. Connectivity across these length scales produces system spanning percolation pathways that control effective permeability --- the overall permeability governing the bulk flow response across a heterogeneous domain between prescribed inlet and outlet boundaries.}
  \label{fig_qoi_effective_permeability}
\end{figure}



As illustrated in Figure \ref{fig_qoi_effective_permeability}, effective permeability is directly related to percolation, the movement and filtering of fluid through porous material. QoIs governed by fracture matrix interfaces, such as effective permeability, matrix diffusion, storage, reaction and heat exchange, depend strongly on the full spectrum of fracture lengths in a geologic network \cite{ViswanathanEtAl2022}. Reduced order models, e.g. upscaling or course graining techniques, which truncate fracture length scales can introduce significant estimation error \cite{PachalievaEtAl2023,WellmanShapiroHill2009}.


\subsection{Discretization of Fracture Networks}\label{sec:dis_fn}

Computational models of subsurface fracture networks vary parameters representative of the statistical properties of geological formations such as the permeability tensor (\(A\)) and fluid source/sink term (\(f\)) outlined in Equation \eqref{eqn:ssd_pde}. The spatial domain of the network \(D\) is meshed into grid cells producing an extensive system of linear equations. Crucial features of fluid flow through fractured media are characterized by this discretized physical domain.

Modeling flow in multiscale geologic networks is extremely challenging due to the enormous range of fracture length scales. For example, discretizing a 10 km ($10^4$ m) 3D domain down to a mesh resolution of 1 mm ($10^{-3}$ m) results in length scales spanning seven orders of magnitude and a large linear system with $10^{21}$ unknowns. Cutting-edge classical algorithmic computational complexity for solving such systems scales linearly in system size (in time and space).





The simulation of intricate, heterogeneous geophysical systems typically requires identifying critical features which are most impactful in estimating QoI while abstracting away complexity. Quantum approaches may enable pinpointing which features are significant in hydrological models. For example, quantum methods could help distinguish fracture distribution regimes in which many fracture scales must be resolved from regimes in which major structures dominate system behavior and smaller fractures can be incorporated into an effective matrix permeability. In a densely connected network, small fractures may influence connectivity between larger features and therefore substantially affect flow. By contrast, in a sparsely fractured medium, the QoI may be governed primarily by large scale fracture pathways. Similarly, widely varying network properties such as aperture or permeability may result in small but unusually conductive fractures that disproportionately drive predictions, conversely fine scale fractures may have little impact in more homogeneous networks.

Discretized fractured subsurface models produce large linear systems --- \(S c = r\) --- that are often ill-conditioned. In such systems, small perturbations in the input can lead to large changes in the solution, with this sensitivity measured by the condition number, \(\kappa(S)=|S||S^{-1}| \). We adopt the notation \(|\bullet|\) to denote the spectral norm, or largest singular value, of the matrix. This corresponds to the maximum factor by which a matrix can stretch a vector. This poses a major challenge for quantum linear system solvers, notably quantum singular value transformation (QSVT), whose runtime complexity scales as \cite{GilyenSuLowWiebe2019}
\begin{equation}
\underbrace{O\!\left(\polylog N\right)}
_{\text{BE cost per query}}
\;
\underbrace{O\!\left(
\kappa_{\mathrm{eff}}\,
\polylog\!\left(
\kappa_{\mathrm{eff}}/\epsilon_{\mathrm{qsvt}}
\right)\right)}
_{\text{QSVT query complexity}}
\label{eqn:qsvt_runtime}
\end{equation}
where \(N\) is the problem size, \(\epsilon_{\mathrm{qsvt}}\) is the target solution accuracy and \(\kappa_{\mathrm{eff}}\) is the effective condition number. Unlike \(\kappa\), which measures the conditioning of the original matrix \(S\), \(\kappa_{\mathrm{eff}}\) also accounts for the conditioning of the scaled, block encoded matrix to which QSVT is applied. Consequently, large effective condition numbers can diminish or eliminate the potential speedups offered by quantum methods. Of particular relevance, the computational cost of the best classical linear system solvers scales at least linearly in system size \(N\), with a dependence on the system matrix conditioning, \(\kappa(S)\). QSVT achieves a complexity growth of \(\operatorname{polylog}N\), governed by the effective system matrix conditioning \(\kappa_{\mathrm{eff}}(U_S)\) where \(U_S\) denotes the block encoding of \(S\).

Applying QSVT to solve a linear system, produces a quantum state \(|c\rangle \propto S^{-1} |r\rangle\) up to some error $\epsilon_{qsvt}$. A good preconditioner facilitates this process by reducing the effective conditioning of the linear system. For example, a left preconditioner \(M^{-1}\) applied to \(S\) acts as an approximate inverse \(M^{-1} \approx S^{-1}\) yielding the preconditioned linear system \(M^{-1} S c = M^{-1} r\) whose effective condition number \(\kappa_{\mathrm{eff,precond}}\) is ideally significantly less than the unconditioned system \cite{LapworthSunderhauf2025,DeimlPeterseim2024QuantumFEM}.

Efficient quantum preconditioners are therefore critical to improve the conditioning of the QLSP, reducing \(\kappa_{\mathrm{eff}}\) (and consequently decreasing the QSVT runtime as seen in Equation \eqref{eqn:qsvt_runtime}), without introducing operations that are themselves too costly to implement. For example, the linear system resulting from the discretization of the unconditioned 3D heterogeneous Poisson equation, Equation~\eqref{eqn:ssd_pde}, has \(\kappa_{\mathrm{uncond}}=O(N^{2/3})\) \cite{LiLu2020ConditionNumbers}.  For multifaceted hydrogeologic systems, an effective preconditioner would ideally yield \(\kappa_{\mathrm{eff,precond}}=O((\log N)^p)\) for a small integer \(p \in \mathbb{N}\), enabling more scalable quantum simulations \cite{GoldenOMalleyViswanathan2022,OrsucciDunjko2021}.

\subsection{Block Encoding, Subnormalization and the Coefficient Oracle \texorpdfstring{of \(D_A\)}{}}
\label{sec:be_subnorm}

\begin{definition}[Block Encoding]
For a non-unitary matrix \(S\), we call the unitary \(U_S\) a \((\gamma(U_S),a,\varepsilon)\)-block encoding of \(S\) if
\begin{equation}
    |
    S
    -
    \gamma(U_S)
    \left(\langle 0^a|\otimes I\right)
    U_S
    \left(|0^a\rangle\otimes I\right)
    |
    \leq
    \varepsilon .
\end{equation}
Here, \(\gamma(U_S)\geq |S|\) is the normalization factor, \(a\) is the number of ancillas, and \(\varepsilon\) is the block encoding error.
    
\end{definition}
The subnormalization factor measures the amplitude loss introduced by the block encoding. For a block encoding $U_S$, we define the subnormalization factor to be \citep{DeimlPeterseim2024QuantumFEM,LapworthSunderhauf2025}
\begin{equation}
    \tilde{\gamma}(U_S)
    :=
    \frac{\gamma(U_S)}{|S|} \ge 1.
    \label{eqn:subnorm_def_methods}
\end{equation}
This factor is important for QSVT because the effective algorithm cost, Equation \eqref{eqn:qsvt_runtime}, is governed by
\begin{equation}
    \kappa_{\mathrm{eff}}(U_S)=\tilde{\gamma}(U_S)\kappa(S)
    \label{eqn:eff_kappa}
\end{equation}
not only by the algebraic condition number \(\kappa(S)\). A quantum preconditioner must reduce conditioning without introducing a large block encoding normalization overhead.

For the heterogeneous steady state diffusion problem \eqref{eqn:ssd_pde}, we use the general matrix valued coefficient \cite{Evans2010PDE}
\begin{equation}
    A:D\to\mathbb{R}^{d\times d},
    \qquad
    \alpha|\eta|^2
    \leq
    \eta\cdot A(x)\eta
    \leq
    \beta|\eta|^2 \label{eqn:ellipticity_bound}
\end{equation}
where \(D:=[0,1]^d\) for fixed dimension \(d\), \(\alpha\) and \(\beta\) are positive constants and the uniform ellipticity bound holds for all \(\eta \in \mathbb{R}^d\) and almost all \(x \in D.\) Let \(\mathcal{G}_L\) be the Cartesian grid of \(D\) consisting of \(2^{dL}\) distinct cubes of width \(h=2^{-L}\) for some \(L \in \mathbb{N}\). As in \citet{DeimlPeterseim2024QuantumFEM}, \(A\) is symmetric positive definite and well approximated by a piecewise constant function on each cell \(j\) of the domain. For each grid cell \(G_j\in \mathcal{G}_L\), let \(A_j:=A|_{G_j}\), where \(A|_{G_j}\) denotes the \(\mathbb{R}^{d\times d}\) coefficient tensor associated with cell \(G_j\), rather than a scalar entry, and define the \(d \times d \) block diagonal matrix
\begin{equation}
    D_A:=\operatorname{diag}(A_j)_j.
\end{equation}
The cellwise diffusion tensor \(A_j\) is the local matrix that maps the
solution gradient to flux on cell \(j\). It encodes the strength and
directionality of diffusion or permeability within that cell \cite{KuzminShashkovSvyatskiy2009}. In the context of our hydrogeologic problem, we take the fractal fracture permeability field to be generated by a compact rule or oracle that computes \(A_j\) efficiently.

The coefficient oracle \(U_A\), which provides a block encoding of \(D_A\), computes the local coefficient block from the cell index \(j\)
\begin{equation}
    |j\rangle|0\rangle \mapsto |j\rangle|A_j\rangle.
\end{equation}


\subsection{Implementation Method for the Preconditioned System}
\label{sec:imp_precond_sys}

Discretizing Equation~\eqref{eqn:ssd_pde} on a three dimensional grid produces the linear system
\begin{equation}
    S c = r \label{eqn:disc_ls}
\end{equation}
where \(S\) is the sparse symmetric positive definite stiffness matrix, \(c\) contains \(N\) unknowns associated with the pressure field \(u\), and \(r\) represents the discretized source/sink term \(f\).  Following the finite element factorization used by~\citet{DeimlPeterseim2024QuantumFEM} in three dimensions, the stiffness matrix may be written as the decomposition
\begin{equation}
    S = C_L^T (D_A \otimes \mathrm{Id}_{2^3}) C_L \label{eqn:uncond_op}
\end{equation}
where \(C_L\) is the finest level gradient factor and \(D_A\) stores the cellwise diffusion coefficients.

With \(F\) denoting the BPX frame operator, the symmetric preconditioned system is decomposed as
\begin{equation}
    F^T S F y = C_F^T (D_A \otimes \mathrm{Id}_{2^3}) C_F y = F^T r \label{eqn:precond_op}
\end{equation}
where \(c = F y\) and \(C_F = C_L F\).

For the QSVT scaling investigation, we work with the corresponding half operator
\begin{equation}
    Y_F = (D_A^{1/2} \otimes \mathrm{Id}_{2^3}) C_F.
    \label{eqn:precond_half_op}
\end{equation}
The half operator \(Y_F\) is derived from Equation \eqref{eqn:precond_op} by factoring \(D_A = D_A^{1/2} (D_A^{1/2})^T\) where \(C_F^T (D_A \otimes \mathrm{Id}_{2^3}) C_F = Y_F^T Y_F\). Note that $D_A$ can always be factorized in this way as under uniform ellipticity (Equation \eqref{eqn:ellipticity_bound}), it is symmetric positive definite \cite{Higham2008Functions}. Similarly, the unconditioned stiffness matrix half operator is
\begin{equation}
    Y_L = (D_A^{1/2} \otimes \mathrm{Id}_{2^3}) C_L.
    \label{eqn:uncond_half_op}
\end{equation}

The factorization in Equation~\eqref{eqn:precond_half_op} is advantageous as it allows us to apply the QSVT procedure on the half operator, \(Y_F\), rather than directly on the full operator \(F^T S F\).  As a result, the relevant condition number is reduced from the condition number of the full system to the square root condition number associated with the half operator.  Consequently, the unconditioned and preconditioned QSVT complexity in Equation \eqref{eqn:qsvt_runtime} is governed by \(\sqrt{\kappa_{\mathrm{eff,uncond}}(U_S)}\) and \(\sqrt{\kappa_{\mathrm{eff,precond}}(U_{F^T S F})}\), respectively.

Rather than extracting the entire solution state \(|c\rangle\) when solving Equation \eqref{eqn:disc_ls}, which contains \(N\) entries and is exponentially large in the number of qubits used to encode it, we efficiently compute a relevant hydrological QoI through the linear functional \(\langle m | c \rangle \propto m^Tc\). The prepared state \(|m\rangle\) selects or weights the portions of the pressure field required for the target QoI, analogous to groundwater flow functionals used to compute quantities such as local hydraulic head or boundary flux~\cite{LykkegaardDodwell2022}. Defining \(\widetilde r=F^Tr\) and \(\widetilde m=F^Tm\), we take \(y=(F^TSF)^+\widetilde r\) and evaluate the QoI as
\begin{equation}
m^Tc=m^TS^{-1}r=m^TF(F^TSF)^+\widetilde r=\widetilde m^T(F^TSF)^+\widetilde r.
\end{equation}
Inserting the decomposition in Equation~\eqref{eqn:precond_op} gives
\begin{equation}
m^Tc=\widetilde m^T\!\left(C_F^T(D_A\otimes\mathrm{Id}_{2^3})C_F\right)^+\widetilde r.
\end{equation}
Using the half operator we have \cite[Sec.~6.2]{DeimlPeterseim2024QuantumFEM}
\begin{equation}
m^Tc=
\left(\left((D_A^{1/2}\otimes\mathrm{Id}_{2^3})C_F\right)^+\widetilde m\right)^T
\left(\left((D_A^{1/2}\otimes\mathrm{Id}_{2^3})C_F\right)^+\widetilde r\right)
=
(Y_F^+\widetilde m)^T(Y_F^+\widetilde r).
\label{eqn:calc_qoi}
\end{equation}

Constructing the preconditioned system seen in Equation \eqref{eqn:precond_op} and calculating the QoI in Equation \eqref{eqn:calc_qoi} requires efficient methods. Optimal block encodings of \(D_A^{1/2}\) and \(C_F\) enable the inexpensive composed block encoding of the half operator \(Y_F\). Optimized state preparation techniques are utilized for the encoding of \(\widetilde r=F^Tr\) and \(\widetilde m=F^Tm\). Similarly, the unconditioned system half operator \(Y_L\) decomposition has efficiently implementable block encodings as seen in \cite{DeimlPeterseim2024QuantumFEM}. Many families of matrices including block diagonal, sparse and discretized operators expressible as linear combinations of unitaries (LCU) may be block encoded at low computational cost \cite{CampsLinVanBeeumenYang2024,GilyenSuLowWiebe2019}.

\subsection{Norm and Subnormalization Bounds for Scalar Diffusion}
\label{sec:scalar_bounds}


We work in the Cartesian setting of Theorems~6.2 and 6.3 of \citet{DeimlPeterseim2024QuantumFEM}: \(D=[0,1]^d\) for fixed \(d\), \(L\ge1\), the \(Q_1\) nodal basis on \(\mathcal{G}_L\) and homogeneous Dirichlet conditions. The diffusion coefficient is specialized to the scalar case \(A(x)=a(x)\mathrm{Id}_d\), where \(a>0\) is constant on every cell \(G_j\in\mathcal G_L\). Retaining the definition of \(D_A\) (Section~\ref{sec:be_subnorm}), we have
\[
(D_A)_{jj}=a|_{G_j}\mathrm{Id}_d,
\qquad
a_{\max}=\lambda_{\max}(D_A)=|D_A|\leq\beta,
\qquad
a_{\min}=\lambda_{\min}(D_A)\geq\alpha
\]
where \(a|_{G_j}\mathrm{Id}_d\) denotes the \(\mathbb{R}^{d\times d}\) scalar coefficient associated with cell \(G_j\). The gradient factors \(C_\ell\), \(\ell=1,\ldots,L\), and the transfer matrices \(\widetilde T_{\ell,L}\), which have orthonormal columns, are those of \citet[Sec.~6]{DeimlPeterseim2024QuantumFEM}. The factorizations of Theorem~6.2 (Equations \eqref{eqn:uncond_op} and \eqref{eqn:precond_op}) and the gradient and transfer encodings of Theorem~6.3 yield the following two propositions.

\begin{proposition}[Bounds for \(S\)]
\label{prop:S_bounds}
The stiffness matrix satisfies
\begin{equation}
\boxed{
\frac{d}{3^{d-1}}\,2^{L(2-d)}|D_A|
\le |S|
\le 4d\,2^{L(2-d)}|D_A|.
}
\label{eqn:S_norm_bound}
\end{equation}
Its normalization and subnormalization satisfy
\begin{equation}
\begin{gathered}
\gamma(U_S)=4d\,2^{L(2-d)}\gamma(U_A),
\\[3pt]
\boxed{
\tilde{\gamma}(U_S)
\le 4\,3^{d-1}\tilde{\gamma}(U_A).
}
\end{gathered}
\label{eqn:S_subnorm_bound}
\end{equation}
\end{proposition}

\begin{proof}
From the factorization, gradient normalization (Theorem~6.2 of \citet{DeimlPeterseim2024QuantumFEM}) and the submultiplicativity of the spectral norm \cite{HornJohnson2013MatrixAnalysis}
\begin{equation}
\begin{aligned}
|S|
&=|C_L^T(D_A\otimes \mathrm{Id}_{2^d})C_L|\\
&\le |D_A||C_L|^2\\
&\le |D_A|\gamma(U_{C_L})^2\\
&=4d\,2^{L(2-d)}|D_A|.
\end{aligned}
\label{eqn:S_upper}
\end{equation}

For the lower bound, write \(a_j=a|_{G_j}\). For scalar \(Q_1\) elements, the standard assembled diagonal formula at an interior vertex \(x_k\) is \cite{ElmanSilvesterWathen2014}
\begin{equation}
S_{kk}
=\frac{d}{3^{d-1}}\,2^{L(2-d)}
\sum_{j:\,x_k\in G_j}a_j.
\label{eqn:assembled_diagonal}
\end{equation}
Each cell touching \(x_k\) contributes
\(a_j\,d\,2^{L(2-d)}/3^{d-1}\) to this diagonal entry.

Choose a cell with coefficient \(a_{\max}\) and an interior vertex \(x_k\)
of that cell; such a vertex exists because \(L\ge1\).
The sum in \eqref{eqn:assembled_diagonal} contains \(a_{\max}\), and all its
terms are positive. Since \(S\) is positive definite, its spectral norm bounds every diagonal entry \cite{HornJohnson2013MatrixAnalysis}, so
\begin{equation}
\begin{aligned}
|S|&\ge S_{kk}\\
&\ge\frac{d}{3^{d-1}}\,2^{L(2-d)}a_{\max}\\
&=\frac{d}{3^{d-1}}\,2^{L(2-d)}|D_A|.
\end{aligned}
\label{eqn:S_lower}
\end{equation}
This proves \eqref{eqn:S_norm_bound}.

The block encoding product rule (Theorem~6.2 of \citet{DeimlPeterseim2024QuantumFEM}) gives
\[
\gamma(U_S)=\gamma(U_A)\gamma(U_{C_L})^2
=4d\,2^{L(2-d)}\gamma(U_A).
\]
Consequently
\begin{equation}
\begin{aligned}
\tilde{\gamma}(U_S)
&=\frac{\gamma(U_S)}{|S|}\\
&\le\frac{4d\,2^{L(2-d)}\gamma(U_A)}
{\dfrac{d}{3^{d-1}}\,2^{L(2-d)}|D_A|}\\
&=4\,3^{d-1}\frac{\gamma(U_A)}{|D_A|}\\
&=4\,3^{d-1}\tilde{\gamma}(U_A).
\end{aligned}
\label{eqn:S_cancellation}
\end{equation}
This proves \eqref{eqn:S_subnorm_bound}.
\end{proof}

\begin{proposition}[Bounds for \(F^TSF\)]
\label{prop:FTSF_bounds}
The block encoding constructed in Theorem~6.3 of \citet{DeimlPeterseim2024QuantumFEM} satisfies
\begin{equation}
\boxed{
\frac{d}{3^{d-1}}|D_A|
\le |F^TSF|
\le 4dL\,|D_A|.
}
\label{eqn:FTSF_norm_bound}
\end{equation}
Its normalization and subnormalization satisfy
\begin{equation}
\begin{gathered}
\gamma(U_{F^TSF})=4dL\,\gamma(U_A),
\\[3pt]
\boxed{
\tilde{\gamma}(U_{F^TSF})
\le 4\,3^{d-1}L\,\tilde{\gamma}(U_A).
}
\end{gathered}
\label{eqn:FTSF_subnorm_bound}
\end{equation}
\end{proposition}

\begin{proof}
Since the transfer matrices have orthonormal columns, the block
decomposition of \(C_F\) (Theorem~6.3 of \citet{DeimlPeterseim2024QuantumFEM}) and the gradient normalizations give
\begin{equation}
\begin{aligned}
|C_F|^2
&=\left|
\sum_{\ell=1}^L2^{-\ell(2-d)}
\widetilde T_{\ell,L}C_\ell C_\ell^T
\widetilde T_{\ell,L}^T
\right|\\
&\le\sum_{\ell=1}^L2^{-\ell(2-d)}|C_\ell|^2\\
&\le\sum_{\ell=1}^L2^{-\ell(2-d)}\gamma(U_{C_\ell})^2\\
&=\sum_{\ell=1}^L2^{-\ell(2-d)}4d\,2^{\ell(2-d)}
=4dL.
\end{aligned}
\label{eqn:CF_upper}
\end{equation}
Therefore
\begin{equation}
|F^TSF|
=|C_F^T(D_A\otimes \mathrm{Id}_{2^d})C_F|
\le |D_A|\,|C_F|^2
\le4dL\,|D_A|.
\label{eqn:FTSF_upper}
\end{equation}

For the lower bound, the finest level columns of \(F\) are
\(2^{-L(2-d)/2}\mathrm{Id}\). Thus the corresponding principal block of \(F^TSF\) is
\[
2^{-L(2-d)}S.
\]
The norm of a principal block cannot exceed the norm of the full matrix \cite{HornJohnson2013MatrixAnalysis}.
Applying Proposition~\ref{prop:S_bounds}
\begin{equation}
\begin{aligned}
|F^TSF|
&\ge2^{-L(2-d)}|S|\\
&\ge2^{-L(2-d)}
\frac{d}{3^{d-1}}\,2^{L(2-d)}|D_A|\\
&=\frac{d}{3^{d-1}}|D_A|.
\end{aligned}
\label{eqn:FTSF_lower}
\end{equation}
This proves \eqref{eqn:FTSF_norm_bound}.

Theorem~6.3 of \citet{DeimlPeterseim2024QuantumFEM} supplies the normalization \(4dL\,\gamma(U_A)\). Hence
\begin{equation}
\begin{aligned}
\tilde{\gamma}(U_{F^TSF})
&=\frac{\gamma(U_{F^TSF})}{|F^TSF|}\\
&\le\frac{4dL\,\gamma(U_A)}{\dfrac{d}{3^{d-1}}|D_A|}\\
&=4\,3^{d-1}L\frac{\gamma(U_A)}{|D_A|}\\
&=4\,3^{d-1}L\,\tilde{\gamma}(U_A).
\end{aligned}
\label{eqn:FTSF_cancellation}
\end{equation}
This proves \eqref{eqn:FTSF_subnorm_bound}.
\end{proof}

Both subnormalization bounds contain no explicit factor \(\beta/\alpha\).

\subsection{Effective Condition Number of the Unconditioned and Preconditioned Half Operators}
\label{sec:eff_cn_half_operator}

Theorems~6.2, 6.3 of \citet[Sec.~6]{DeimlPeterseim2024QuantumFEM} show that the preconditioned operator in Equation \eqref{eqn:precond_op} can be constructed as a composed block encoding which includes the diffusion coefficient \(D_A\) and the finest level gradient BPX frame \(C_F=C_L F\). The BPX preconditioner combines contributions from gradients across all levels \(\ell=1,\ldots,L\), from the coarsest to the finest mesh. At each level, the gradient quantifies how the finite element solution varies within mesh elements at that resolution. In particular, for Cartesian grids and scalar diffusion coefficients, Proposition~\ref{prop:FTSF_bounds} gives the subnormalization bound
\begin{equation}
    \tilde{\gamma}(U_{F^TSF})
    \leq
    4\,3^{d-1}L\,
    \tilde{\gamma}(U_A) \label{eqn:sub_norm_b_precond}
\end{equation}
where \(\tilde{\gamma}(U_A)\) is the minimum of the subnormalization over all coefficient blocks in \(D_A\) and \(d\) is a fixed dimension. Note that the ellipticity bounds of Equation \eqref{eqn:ellipticity_bound} imply that \(\kappa(D_A) \leq \beta/\alpha \). That is, the diffusion coefficient conditioning is bounded by the ellipticity ratio \cite[Ch.~1]{GilbargTrudinger2001}. Since the domain \(D\) is partitioned into \(N_{\mathrm{cell}}=2^{dL}\) distinct cells resulting in \(N=(2^L - 1)^d\) interior finite element degrees of freedom, we have \(L \propto \log N\). Crucially, the full operator preconditioning used to construct the block encoding of \(C_F\) avoids a large subnormalization factor. Such a factor would otherwise be introduced by composing the encodings of \(C_L\) and \(F\), both of which are ill-conditioned. Equally important, the BPX frame \(F\) is designed to remove only the mesh dependent ill-conditioning of the level gradients \(C_\ell\), not that arising from the permeability contrast. Because \(C_F\) does not act as an approximate inverse of \(D_A\), composing their block encodings leaves this poor conditioning in \(\kappa(F^TSF)\) without introducing a contrast dependent subnormalization, as shown in Equation~\ref{eqn:sub_norm_b_precond}.

The unconditioned operator in Equation \eqref{eqn:uncond_op} is similarly a composed block encoding which includes the diffusion coefficient \(D_A\) and the finest level finite element gradient factor \(C_L\). On a Cartesian grid with a scalar diffusion coefficient, Proposition~\ref{prop:S_bounds} leads to the subnormalization bound
\begin{equation}
    \tilde{\gamma}(U_{S})
    \leq
    4\,3^{d-1}\,
    \tilde{\gamma}(U_A) \label{eqn:sub_norm_b_uncond}
\end{equation}

These subnormalization bounds have important consequences for the effective conditioning of the 3D heterogeneous Poisson equation \eqref{eqn:ssd_pde} investigated in this work. For the coefficient block encoding of Section~\ref{sec:qc_precond}, \(\tilde{\gamma}(U_A) = O(1)\). The effective condition numbers for the preconditioned \(Y_F\) and unconditioned \(Y_L\) half operators introduced in Equations \eqref{eqn:precond_half_op} and \eqref{eqn:uncond_half_op} respectively, follow from Equation \eqref{eqn:eff_kappa}
\begin{equation}
    \kappa_{\mathrm{eff},\mathrm{precond}}\Big(U_{\scalebox{0.9}{\(\textstyle(D_A^{1/2} \otimes \mathrm{Id}_{2^3}) C_F\)}}\Big)
    =
    O\Big(\underbrace{\log N^{1/2}}_{\tilde{\gamma}(U_{Y_F})} \cdot \underbrace{\sqrt{\frac{\beta}{\alpha}}\,\log N^{1/2}}_{\kappa_{\mathrm{precond}}(Y_F)}\Big)
    \label{eqn:kappa_eff_precond_full}
\end{equation}

\begin{equation}
    \kappa_{\mathrm{eff},\mathrm{uncond}}\Big(U_{\scalebox{0.9}{\(\textstyle(D_A^{1/2} \otimes \mathrm{Id}_{2^3}) C_L\)}}\Big)
    =
    O\Big(\underbrace{1}_{\tilde{\gamma}(U_{Y_L})} \cdot \underbrace{\sqrt{\frac{\beta}{\alpha}}\,N^{1/3}}_{\kappa_{\mathrm{uncond}}(Y_L)}\Big) \label{eqn:kappa_eff_uncond_full}
\end{equation}

It should be noted that the \(\kappa_{\mathrm{uncond}}(Y_L)\) scaling in Equation \eqref{eqn:kappa_eff_uncond_full} results from the expected mesh dependent conditioning of the discretized Laplacian, producing a stiffness matrix which satisfies \(\kappa(S)=O(\beta/\alpha \;h^{-2})=O(\beta/\alpha \; N^{2/3})\) where \(h=2^{-L}\) is the mesh width \cite{LiLu2020ConditionNumbers}. Under standard assumptions, classical BPX theory supports mesh independent conditioning \(O(1)\) \cite{BachmayrKazeev2020, BraccoChoGiannelliVazquez2021}. For the highly heterogeneous structured coefficients explored in this analysis, BPX frame preconditioning reduces the mesh dependent conditioning to \(\kappa(F^TSF)=O(\beta/\alpha \; \log N)\) \cite{JungNicaiseTabka2002,XuZhu2008} yielding the \(\kappa_{\mathrm{precond}}(Y_F)\) scaling seen in Equation \eqref{eqn:kappa_eff_precond_full}.

Thus BPX frame preconditioning removes the dominant mesh dependent conditioning, replacing the unconditioned half operator scaling in system size \(N^{1/3}\) by a logarithmic dependence on \(N\). Nevertheless, the effective QSVT cost in Equation \eqref{eqn:qsvt_runtime} can be primarily driven by the ellipticity ratio \(\beta/\alpha\), which bounds the diffusion contrast from above and affects the cost through coefficient induced conditioning that is not removed by the preconditioner.

\subsection{Block Encoding of the Heterogeneous Preconditioned Half Operator \texorpdfstring{\(\left(D_A^{1/2}\otimes \mathrm{Id}_{2^3}\right)C_F\)}{}}
\label{sec:qc_precond}

\begin{figure}[htb]
  \centering
  \includegraphics[width=0.95\textwidth]{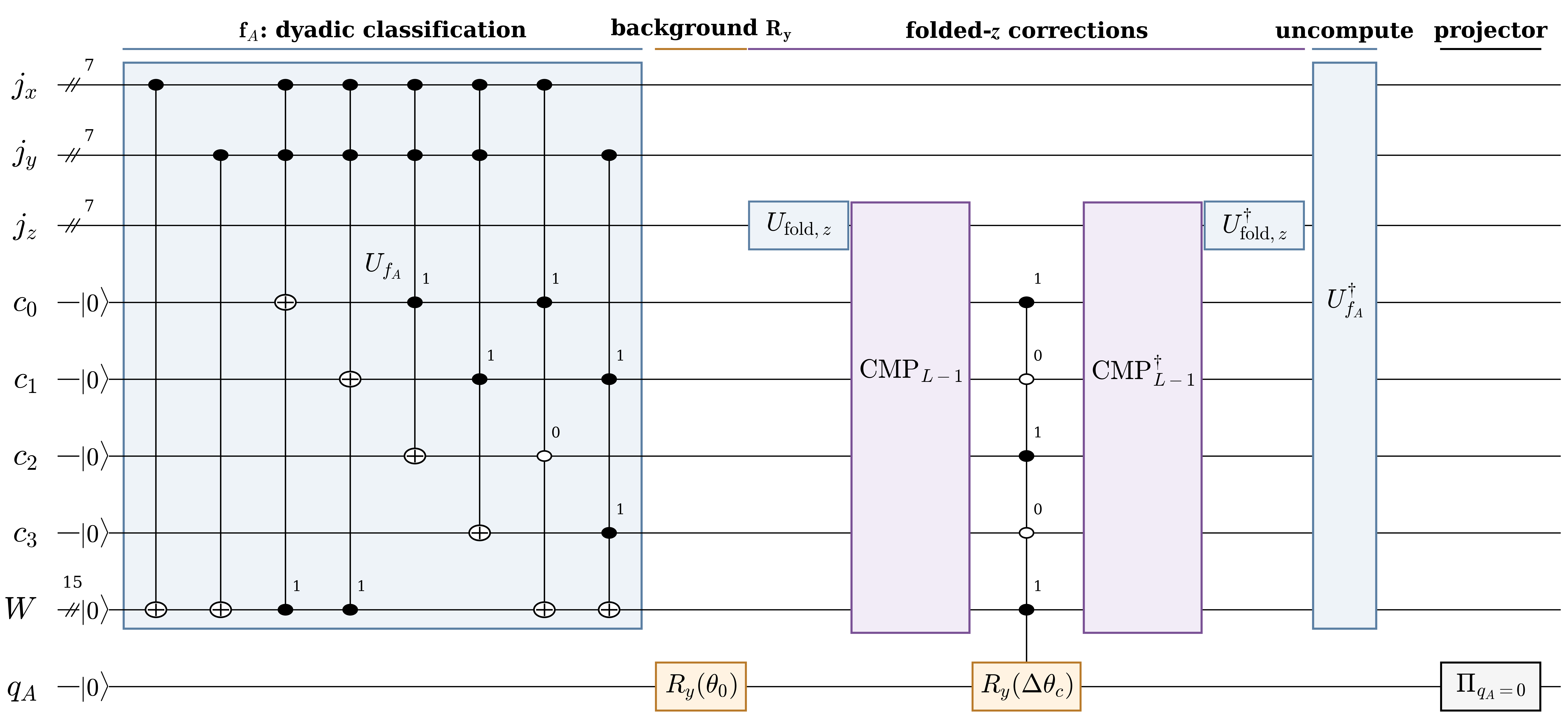}
    \caption{\textbf{Block encoding of the heterogeneous fracture coefficient \(\boldsymbol{D_A^{1/2}}\):}
    Shown for \(d=3\) and \(L=7\), the reversible oracle \(U_{f_A}\) classifies the \(x\)-\(y\) coordinates into permeability classes across eight dyadic scales. The class dependent folded \(z\) coordinate determines whether a cell lies within a fracture that extends in the \(z\) direction, while a background rotation followed by class controlled corrections encodes \(\cos(\theta_c/2)=\sqrt{a_c/a_{\max}}\) in the \(|q_A\rangle=|0\rangle\) amplitude. Uncomputing the classifier and workspace yields the projected block \(D_A^{1/2}/\sqrt{a_{\max}}\).}
  \label{fig:block_encoding_DA}
\end{figure}

The heterogeneous preconditioned half operator is obtained by composing the
coefficient block encoding with the BPX frame gradient block encoding (Equation \eqref{eqn:precond_half_op}). 
The quantum circuit first applies \(U_{C_F}\) and then
\(U_{D_A^{1/2}}\) yielding a block encoding of \(Y_F\) with normalization
\(\gamma(U_{Y_F})=2\gamma(U_{D_A^{1/2}})\sqrt{dL}\) (Theorem 6.3 of \citet{DeimlPeterseim2024QuantumFEM})
\begin{equation}
    Y_F
    = \left(D_A^{1/2}\otimes\mathrm{Id}_{2^d}\right)C_F,
    \qquad
    C_F=C_L F.
    \label{eqn:precond_half_op_fpc}
\end{equation}
where \(L\in\mathbb{N}\) is the finest level mesh, \(d\) is a fixed dimension and \(\gamma(U_{D_A^{1/2}})\) is the normalization factor associated with the block encoding of the square root of the diffusion coefficient.

The implementation of the block encoding of \(C_F\) is described
in~\cite{DeimlPeterseim2024QuantumFEM}. We therefore turn our attention to
the heterogeneous coefficient and let
\begin{equation}
D_A^{1/2}
=
\bigoplus_{J\in\mathcal G_L} A_J^{1/2}
\end{equation}
represent the block diagonal square root resulting from the direct sum of
cellwise diffusion tensors. Where, \(J\in\mathcal G_L\) indexes a cell of the
finest level mesh \(L\) and \(A_J\in\mathbb R^{d\times d}\) is the symmetric
positive definite matrix describing the local diffusion magnitude and
directional dependence within that cell.


Figure~\ref{fig:block_encoding_DA} illustrates an efficient block encoding of the heterogeneous fracture permeability coefficient \(D_A^{1/2}\) for \(d=3\), \(L=7\) and normalization factor \(\gamma(U_{D_A^{1/2}})=\sqrt{a_{\max}}\). We construct a quantum circuit consisting of two main components. First, the fracture coefficient oracle \(U_{f_A}\) computes the permeability classes associated with each cell in the \(x\)-\(y\) plane from its dyadic fracture level, a level in the recursive fractal hierarchy where horizontal and vertical fracture lengths decrease by a factor of two, and orientation. The folded \(z\) coordinate, which reflects vertical coordinates about the domain midpoint (z=0.5), determines whether the cell lies within the corresponding fracture span extending in the \(z\) direction. Second, a background rotation \(R_y(\theta_0)\) and class controlled correction rotations \(R_y(\Delta\theta_c)\) encode the associated cellwise permeability in the signal qubit amplitude \(|0\rangle_{q_A}\). The permeability field generated by this quantum circuit is identical to the classical fractal fracture coefficient shown in Figure \ref{fig:3dfnstack} (refer to Section \ref{sec:rep_3d_fn} for details). In this scalar isotropic example, \(A_j=a_j\mathrm{Id}_3\), so diffusion is
direction independent and determined entirely by the positive scalar
permeability coefficient \(a_j\). A cell is addressed by three directional seven qubit registers \(|j\rangle=|j_x\rangle|j_y\rangle|j_z\rangle\), where
\(j_x,j_y,j_z\in\{0,\ldots,127\}\).

The fracture coefficient function
\(f_A(j_x,j_y)\in\{0,\ldots,2L+1\}\) assigns each cell in the \(x\)-\(y\)
plane to one of \(2L+2=16\) permeability classes based on its dyadic fracture
level and orientation. Boolean predicates determine whether the cell belongs
to a horizontal or vertical fracture at each scale \(2^{-\ell}\). A class value of \(c=f_A(j_x,j_y)=0\) denotes the low permeability rock matrix, while larger
class values correspond to larger and more permeable fractures.

The folded coordinate
\(u_z(j_z)=\min(j_z,2^L-1-j_z)\) determines whether the cell lies within the
class dependent fracture span extruded in the \(z\) direction through the predicate \(P_z(c,j_z)=[\,u_z(j_z)\geq z_{\min}(c)\,]\). The respective cellwise
permeability coefficient is
\begin{equation}
a_j(j_x,j_y,j_z)
=
\begin{cases}
a_c,
&
c=f_A(j_x,j_y)>0
\ \text{and}\
P_z(c,j_z)=1,
\\
a_{\min},
&
\text{otherwise}.
\end{cases}
\end{equation}

The fracture permeability class function \(f_A\) provides a compact Boolean
description of the heterogeneous fractal fracture pattern, while
\(A_j=a_j\mathrm{Id}_3\) is the associated cellwise permeability field scalar used to
construct \(D_A^{1/2}\). The reversible oracle \(U_{f_A}\) computes the
permeability class using the workspace register \(|W\rangle\), storing the
result in the four qubit register \(|c\rangle\). The coordinate registers pass
through unchanged.

As shown in Figure~\ref{fig:block_encoding_DA}, the background rotation
\(R_y(\theta_0)\), where
\(\theta_0=2\arccos\sqrt{a_{\min}/a_{\max}}\), encodes the rock matrix on
\(|q_A\rangle\). For each active class \(c=1,\ldots,2L+1\), \(|c\rangle\)
and \(P_z(c,j_z)\) control \(R_y(\Delta\theta_c)\), where
\(\Delta\theta_c=2\arccos\sqrt{a_c/a_{\max}}-\theta_0\), encoding
the class dependent fracture permeability.

The inverse comparator, inverse \(z\) folding operation, and inverse oracle
\(U_{f_A}^{\dagger}\) then uncompute the class and workspace registers (returning them to zero) while retaining the permeability field coefficient in the signal amplitude \(|0\rangle_{q_A}\). The complete circuit therefore satisfies
\begin{equation}
U_{D_A^{1/2}}
|j\rangle|0\rangle_c|0\rangle_W|0\rangle_{q_A}
=
|j\rangle|0\rangle_c|0\rangle_W
\left(
\sqrt{\frac{a_j}{a_{\max}}}|0\rangle_{q_A}
+
\sqrt{1-\frac{a_j}{a_{\max}}}|1\rangle_{q_A}
\right).
\end{equation}

The register \(|c\rangle\) stores the permeability class, \(|W\rangle\) specifies the
fifteen qubit classifier workspace and \(|q_A\rangle\) is the coefficient
signal qubit. Projection onto the \(c=W=q_A=0\) subspace block encodes
\(D_A^{1/2}/|D_A^{1/2}|\), with
\(|D_A^{1/2}|=\sqrt{a_{\max}}\).

We use QSVT to approximate the pseudo inverse of the half operator \(Y_F^+\) in
Equation~\eqref{eqn:precond_half_op_fpc}. Following the inverse polynomial construction of \citet[Sec.~6.3]{DeimlPeterseim2024QuantumFEM}, we approximate
\(z^{-1}\) on \([1/\kappa,1]\) by the odd Chebyshev polynomial \cite{GilyenSuLowWiebe2019}
\begin{equation}
    \tilde p(z)
    =
    4\sum_{j=0}^{J}
    (-1)^j
    \frac{\sum_{k=j+1}^{K}\binom{2K}{K+k}}{2^{2K}}
    T_{2j+1}(z),
    \qquad
    p(z)=\frac{\tilde p(z)}{\gamma},
    \qquad
    \gamma=\max_{z\in[-1,1]}|\tilde p(z)| .
    \label{eqn:qsvt_chebyshev_poly}
\end{equation}
The normalization by \(\gamma\) enforces the QSVT boundedness condition. The polynomial parameters are
\begin{equation}
    K =
    \left\lceil
        \kappa^2
        \log\!\left(
            \kappa\epsilon_{\mathrm{qsvt}}^{-1}
        \right)
    \right\rceil,
    \qquad
    J =
    \left\lceil
        \sqrt{
            K\log\!\left(
                4K\epsilon_{\mathrm{qsvt}}^{-1}
            \right)
        }
    \right\rceil.
    \label{eqn:qsvt_KJ_methods}
\end{equation}
Since the polynomial parameterized by \(J\) has degree \(d_{\mathrm{qsvt}}=2J+1\) and requires \(\mathcal{O}(J)\)
block encoding queries, we use \(J\) as a proxy for query complexity. Note that the QSVT phase sequence contains \(2J+2\) phases, synthesized using \texttt{pyqsp} \cite{MartynRossiTanChuang2021}.

\section{Results}
\label{sec:results}

In this section first, extending the work of \citet{DeimlPeterseim2024QuantumFEM}, this study investigates quantum preconditioners with heterogeneous diffusion coefficients in the context of complex subsurface flow applications. We introduce a quantum circuit (QC) implementation of the heterogeneous preconditioned operator to assess the viability of executing such a QC on today's noisy intermediate scale quantum (NISQ) devices. Next, we compare the performance of the preconditioning method of \citet{DeimlPeterseim2024QuantumFEM} in solving hydrogeologic fracture flow problems with the same method applied without preconditioning. Finally, we conclude by analyzing the overall QLS runtime complexity for preconditioned vs unconditioned approaches and compare them to classical linear system solver methods.

\subsection{Representation of 3D Fracture Networks}
\label{sec:rep_3d_fn}


\begin{figure}[htb]
  \centering
  \includegraphics[width=0.85\textwidth]{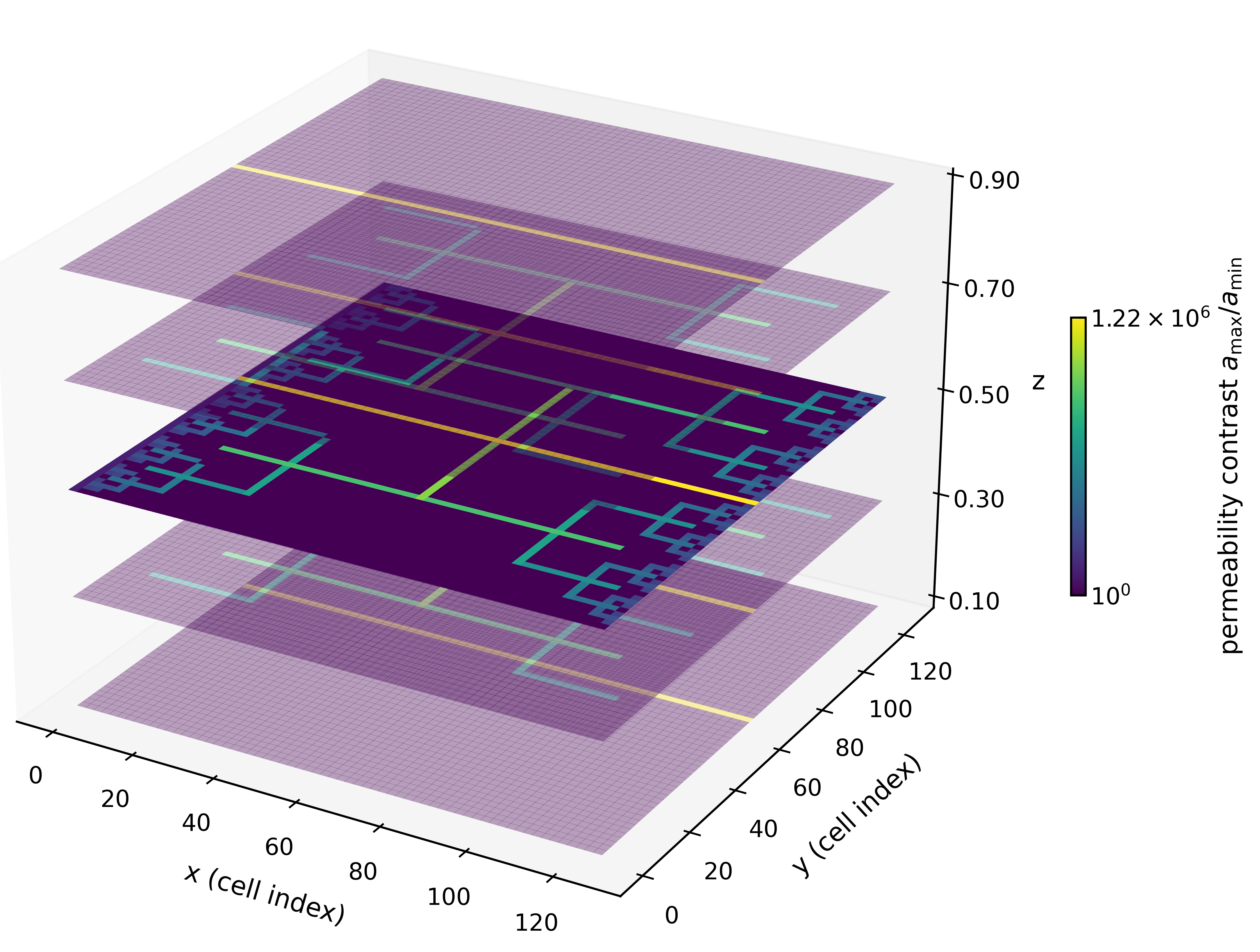}
    \caption{\textbf{3D fractal fracture network structure:} Stacked surface visualization of permeability slices at \(z=0.10/0.90,0.30/0.70,0.50\) from a recursive 3D fractal fracture system. The network is generated by extending a 2D fractal fracture pattern in the vertical direction, producing connected fracture pathways across depth. In this variable contrast system, fracture permeability contrast scales down over eight dyadic scales as fractures become smaller: the largest fractures have contrasts of approximately \(1.22 \times 10^{6}\), while the smallest fractures have contrasts of \(10^{1}\) or less \cite{Pechan2026BlockEncoding, golden2022quantum}.} \label{fig:3dfnstack}
\end{figure}

In this research, we evaluate the effectiveness of the preconditioning method of \citet{DeimlPeterseim2024QuantumFEM} on 3D fracture systems with spatially varying permeability distributions. The number of steps \(J\) required for the QSVT linear system solver in Equation \eqref{eqn:qsvt_runtime} to reach accuracy \(\epsilon\) is analyzed as the system size \(N\) increases. This scaling is compared between the preconditioned and unconditioned approaches. Our aim is to empirically evaluate the viability, accuracy, and scalability of QSVT based quantum linear system methods in settings that resemble complex real world subsurface heterogeneity.  In particular, we examine how incorporating a Bramble–Pasciak–Xu (BPX) \cite{BramblePasciakXu1990} based preconditioner affects solver performance for geologic fracture systems. Since current noisy intermediate scale quantum (NISQ) hardware cannot implement the large block encodings and error corrected circuits required for these subsurface flow instances, we simulate the QSVT runtime classically. The primary quantum hardware limitation is the lack of fault tolerant, error corrected architectures capable of supporting the large operator dimensions and circuit depths required by the algorithm \cite{Preskill2018NISQ}. 

The underlying hydrological data are generated using the DPFEHM framework \cite{OMalley2023DPFEHM}, a differentiable simulator for subsurface flow and transport, which produces fracture network permeability fields for subsurface flow simulations. Fracture permeability is assigned through a positively correlated power-law relationship \cite{Hyman2016FractureSizeTransmissivity} between fracture transmissivity and fracture length using parameters which control the distribution of effective permeability across the network. Since permeability is proportional to transmissivity divided by fracture aperture, this construction links the geometric hierarchy of the fracture network directly to the heterogeneous permeability field used in the flow solve.  Larger fractures therefore tend to contribute stronger long range hydraulic connectivity while smaller fractures provide less pronounced local fluctuations in permeability.

We focus on variable contrast fractal fracture systems, in which the permeability contrast decreases with fracture size \cite{Pechan2026BlockEncoding, golden2022quantum}.  The local permeability contrast is defined as
\begin{equation}
    C_f = \frac{a_f}{a_m}
\end{equation}
where \(a_f\) is the permeability assigned to a fracture cell and \(a_m\) is the surrounding matrix permeability. This fracture permeability relative to that of the underlying rock matrix is a critical parameter in analyzing fracture systems. As illustrated in Figure~\ref{fig:3dfnstack}, the network permeability contrast typically spans several orders of magnitude. In the figure, the largest fractures have contrasts of \(1.22 \times 10^6\), while the smallest fractures have contrasts near the matrix value. The gradient scale represents low and high permeability contrasts, with the smallest fractures exhibiting the least contrast. The contrast is scaled according to a square root dependence on fracture length \cite{Hyman2016FractureSizeTransmissivity}
\begin{equation}
    C_f(r) \propto \sqrt{r}
\end{equation}
where \(r\) denotes the fracture length and the proportionality constant is chosen so that the prescribed maximum and minimum fracture contrasts are attained.  This scaling captures the physical assumption that permeability heterogeneity is strongly influenced by the interaction of fractures of different lengths, especially near percolation thresholds where connected high permeability pathways emerge \cite{deDreuzyDavyBour2001}.

For our QSVT experiments, a 3D fractal fracture permeability field (as illustrated in Figure \ref{fig:3dfnstack}) is encoded as a positive cellwise scalar coefficient.  On each cell \(j\), the scalar permeability \(a_j\) defines the local diffusion block
\begin{equation}
    A_j = a_j \mathrm{Id}_{3} \label{eq:fpf_cell}
\end{equation}
The block diagonal operator \(D_A\) is then formed by collecting these local coefficient blocks over all cells.  The heterogeneous permeability field of the fracture network enters the stiffness matrix directly through \(D_A\) as seen in Equation \eqref{eqn:precond_op}.

The preconditioner implementation we employ incorporates these fracture network coefficients into the Bramble–Pasciak–Xu (BPX) \cite{BramblePasciakXu1990} frame construction of \citet{DeimlPeterseim2024QuantumFEM}. In this construction the isotropic diffusion coefficient \(D_A\) of the fractal fracture permeability field \(A\) is well approximated by a piecewise constant function \(A : \mathbb{R}^3 \to \mathbb{R}^{3 \times 3}\) (for our three dimensional problem domain) which is efficiently computable (refer to Section \ref{sec:be_subnorm}) \cite[Sec.~2]{DeimlPeterseim2024QuantumFEM}. That is, each cell \(j\) of the \(N\) cell domain has a constant permeability value \(a_j\).

Recall that (Section \ref{sec:dis_fn}, Section \ref{sec:eff_cn_half_operator}) the effective condition number of the preconditioned system is
\begin{equation}  
    \kappa_{\mathrm{eff,precond}}(U_{F^T S F}) = \tilde{\gamma}(U_{F^T S F})\,\kappa_{\mathrm{precond}}(F^T S F) \label{eqn:kappa_eff_precond_FTSF}
\end{equation}
where \(\tilde{\gamma}\) is the subnormalization factor, which measures how much larger the block encoding scaling factor is than the operator norm of the encoded matrix, and
\(\kappa_{\mathrm{precond}}\) is the condition number of the underlying matrix \(F^TSF\). Notably, the query complexity of QSVT depends not only on the condition number of the preconditioned system, but also on the subnormalization incurred by the input block encoding. The subnormalization associated with the preconditioned system is bounded independently of the ellipticity bounds of the heterogeneous coefficient \(\alpha\) and \(\beta\) (refer to Section \ref{sec:scalar_bounds}), while the conditioning \(\kappa_{\mathrm{precond}}\) depends on them (refer to Section \ref{sec:eff_cn_half_operator}). For the scalar fracture permeability fields used here, the sharp ellipticity constants are chosen as \cite{TrefethenBau1997}
\begin{equation}
    \frac{\beta}{\alpha}=\frac{a_{\max}}{a_{\min}} = \kappa(D_A)\label{eqn:gamma_precond}
\end{equation}
where \(\alpha=a_{\min}\), \(\beta=a_{\max}\) and  \(a_{\max}/a_{\min}\) is the ratio of the maximum to minimum permeability field values or the permeability coefficient contrast.

In our experiments the quantity of interest is computed after solving the discretized system in Equation \eqref{eqn:disc_ls}. We take the continuous source term in Equation \eqref{eqn:ssd_pde} to be \(f:=1\), so that on a uniform three dimensional grid with \(2^L\) cells per coordinate direction where \(L \in \mathbb{N}\), the discrete right hand side \(r\) and QoI vector \(m\) are
\begin{equation}
    m = 2^{-Ld}(1,\ldots,1)^T = r
    \qquad \text{where} \ d=3.
\end{equation}
Each entry of \(r\) represents the cell volume and the entries sum to one on the unit domain.  Using the same volume weighted vector for \(m\) allows \(m^T c\) to extract the average pressure over the domain. The average pressure QoI is represented by (Equation \eqref{eqn:calc_qoi})

\begin{equation}
m^Tc=
\left(\left((D_A^{1/2}\otimes\mathrm{Id}_{2^3})C_F\right)^+\widetilde m\right)^T
\left(\left((D_A^{1/2}\otimes\mathrm{Id}_{2^3})C_F\right)^+\widetilde r\right)
\label{eq:qoi_compute}
\end{equation}
where \(c=S^{-1}r\) is the solution of the linear system, \(\tilde{r} = F^T r\) is the preconditioned right hand side of Equation \eqref{eqn:precond_op} and the preconditioned QoI vector \(\tilde{m} = F^T m\). The solution state \(|c\rangle\) of the quantum linear system problem (QLSP) is exponentially large. Therefore, a linear functional of the solution state \(|c\rangle\) and QoI vector state \(|m\rangle\) is applied to encode the average pressure QoI into the amplitude of a single qubit output register \(\langle m|c \rangle \propto m^T c\).

The precondtioner quantum circuit implementation and quantum resource studies presented in Sections \ref{sec:qc_precond_results} and \ref{sec:qrc_wall_clock} respectively, are classically simulated using the IBM Qiskit framework \cite{JavadiAbhariEtAl2024Qiskit}. In contrast, the QSVT experiments reported in Section~\ref{sec:qsvt_sim_results} do not simulate full quantum circuits.  Due to the large block encodings, high polynomial degrees and operator dimensions required by the 3D fracture systems, we instead simulate the QSVT algorithm classically at the operator level. The classical QSVT simulation evaluates the implicit matrix-vector product of the preconditioned half operator \(Y_F = (D_A^{1/2} \otimes \mathrm{Id}_{2^3}) C_F\) in Equation \eqref{eqn:precond_half_op}, estimates the effective preconditioned factor \(\kappa_{\mathrm{eff,precond}}(U_{Y_F})\) and computes the corresponding QSVT polynomial parameters \(K\) and \(J\) described in Section~\ref{sec:qc_precond}. Finally, the QSVT approximate inverse \(Y_F^+\) is applied to compute the QoI (average pressure over the domain) as illustrated in Equation \eqref{eq:qoi_compute}.

The numerical study considers 3D fractal fracture coefficeint systems with problem sizes \(N\) ranging from approximately \(10^2\) to \(10^9\) unknowns and permeability contrasts ranging from \(10^1\) up to \(10^{6}\). We report the QSVT step count \(J\) required to achieve error tolerance \(\epsilon_{\mathrm{qsvt}}\) when estimating the QoI for both unconditioned and preconditioned systems. This allows us to test the expected unconditioned scaling, \(O(\sqrt{a_{\max}/a_{\min}}\,N^{1/3})\), against the preconditioned scaling, \(O(\sqrt{a_{\max}/a_{\min}}\,\log N)\), as described in Section \ref{sec:eff_cn_half_operator} Equations \eqref{eqn:kappa_eff_uncond_full} and \eqref{eqn:kappa_eff_precond_full}. All figures and tables in Section~\ref{sec:qsvt_sim_results} are generated from this classical QSVT simulation; realizing the corresponding large scale geophysical calculations on quantum hardware would require fault-tolerant quantum computers (FTQC). Such systems are not expected in the near term with sufficient qubit counts, gate depths, and block encoding resources \cite{YanEtAl2025Noisy,IBMQuantumRoadmap2025}.

\subsection{Quantum Circuit Implementation for Heterogeneous Preconditioner \texorpdfstring{\(\left(D_A^{1/2}\otimes \mathrm{Id}_{2^1}\right)C_F\)}{}}
\label{sec:qc_precond_results}

\begin{figure}[htb]
  \centering
  \includegraphics[width=0.85\textwidth]{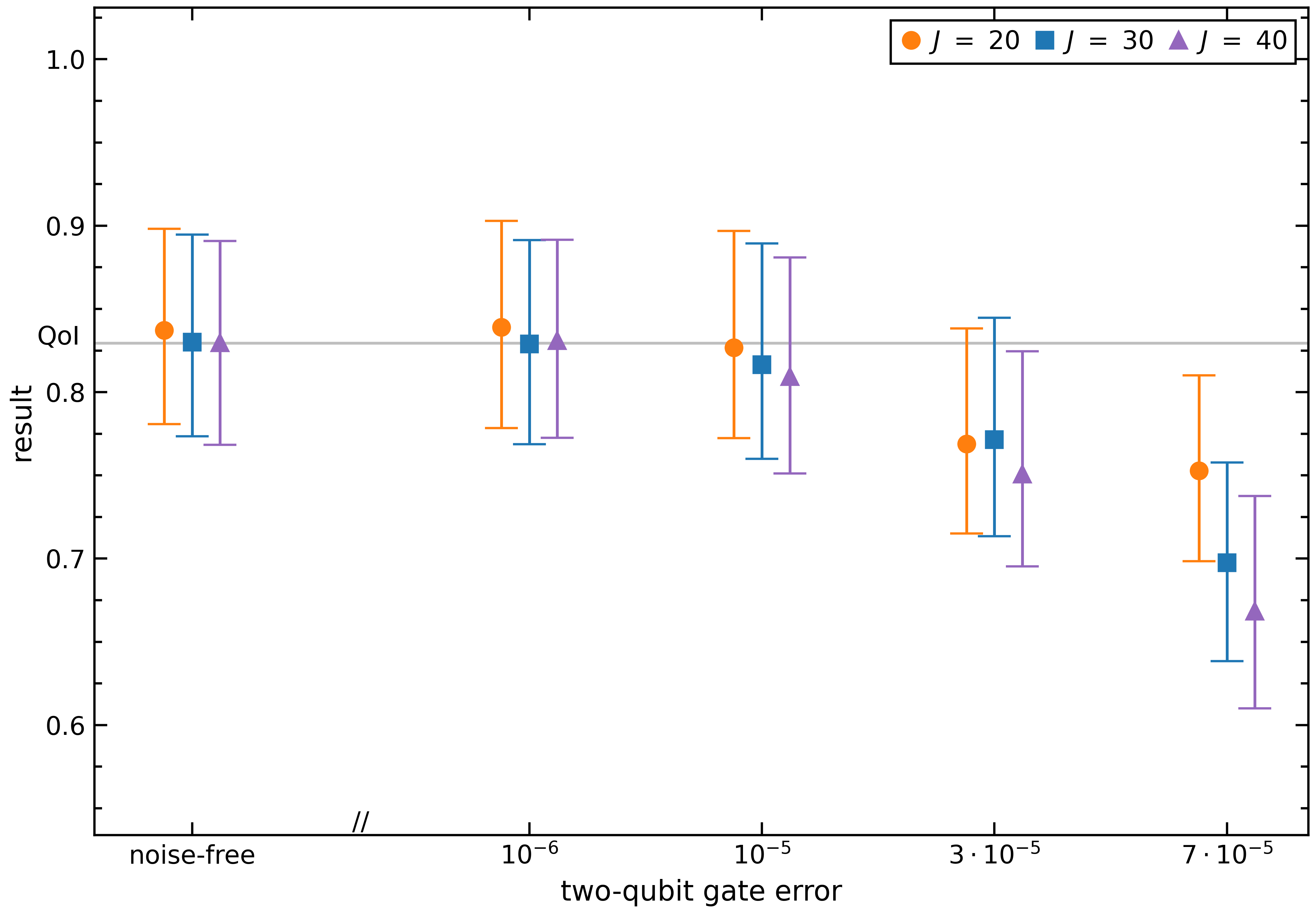}
    \caption{\textbf{Noise sensitivity of the \(\boldsymbol{d=1}\), \(\boldsymbol{L=4}\) heterogeneous preconditioner QoI solve:} QSVT is applied to
    \(Y_{F}=(D_A^{1/2}\otimes \mathrm{Id}_{2^1})C_F\), with \(J\in\{20,30,40\}\) and polynomial degree \(2J+1\). Each marker is the mean of \(200\) runs containing \(10^5\) measurements and the error bars show \(95\%\) confidence intervals. The gray horizontal line denotes the exact QoI value of \(0.8295\). Note: noise on both one- and two-qubit gates is simulated with single qubit error expressed as \(\epsilon_1=10^{-2}\epsilon_2\).}
    \label{fig:heterogeneous_nisq_noise}
\end{figure}

We extend the homogeneous preconditioner experiment of \citet[Sec.~7.1]{DeimlPeterseim2024QuantumFEM} to a heterogeneous fracture permeability field to assess the sensitivity of the quantum BPX frame preconditioner and QSVT solver to noise representative of present NISQ hardware. We consider the \(d=1\), \(L=4\) problem with \(16\) cells and permeability
\begin{equation}
    a=\left(0.1,0.1,0.1,0.1,0.1,0.1,0.1,0.1,\,1,\,0.1,0.1,0.1,0.1,0.1,0.1,0.1\right).
    \label{eqn:heterogeneous_nisq_coefficient}
\end{equation}
The coefficient \(a\) represents a single fracture located at cell index \(8\) surrounded by a rock matrix with a permeability contrast of \(10^1\) (one order of magnitude). The heterogeneous preconditioned half operator is (Equation \eqref{eqn:precond_half_op})
\begin{equation}
    Y_{F}=\left(D_A^{1/2}\otimes \mathrm{Id}_{2^1}\right)C_F,\qquad C_F=C_LF.
    \label{eqn:heterogeneous_nisq_half_operator}
\end{equation}
The \(C_F\) circuit coherently implements the multilevel BPX frame and finite element gradient by placing the level register in superposition and applying the corresponding level dependent gradient and transfer operations to each branch. The coefficient circuit computes the low or high permeability class \(f_A(J)\) where \(J\) indexes a cell of the finest level gradient mesh, encodes \(\sqrt{a_J/a_{\max}}\) through a class controlled \(R_y\) rotation and uncomputes the class workspace before composing the block encodings of \(D_A^{1/2}\) and \(C_F\) (refer to Section \ref{sec:qc_precond}). For this problem
\begin{equation}
    \kappa_{\mathrm{eff},\mathrm{precond}}(U_{Y_F})\approx8.9,\quad\epsilon_{\mathrm{qsvt}}=0.1,\quad J\in\{20,30,40\},\quad K=360,\quad d_{\mathrm{qsvt}}=2J+1.
    \label{eqn:heterogeneous_nisq_qsvt_parameters}
\end{equation}

Each complete block encoding, including its domain and image projector circuits, is simplified and transpiled into the target hardware’s native gate set which uses controlled Z gates for its entangling operations. All two-qubit interactions are therefore expressed as CZ gates which account for algorithmic entangling gates and additional gates required for routing. Table \ref{tab:heterogeneous_nisq_resources} compares the approximate homogeneous and heterogeneous preconditioner quantum resource requirements including circuit CZ gate counts. The complete heterogeneous circuit \(U_{Y_F}\), incorporating the factor \(D_A^{1/2}\), requires \(\simeq450\) CZ gates vs \(\simeq250\) CZ gates for the homogeneous circuit \(U_{C_F}\).

\begin{table}[t]
    \centering
    \caption{Quantum resources for the complete \(d=1\), \(L=4\) block encodings.}
    \label{tab:heterogeneous_nisq_resources}
    \small
    \begin{tabular}{@{}lrrrr@{}}
        \toprule
        Complete block encoding & Qubits & Depth & One-qubit gates & CZ gates \\
        \midrule
        Homogeneous \(U_{C_F}\) & \(13\) & \(650\) & \(1000\) & \(250\) \\
        Heterogeneous \(U_{Y_F}\), \(Y_{F}=(D_A^{1/2}\otimes \mathrm{Id}_{2^1})C_F\) & \(15\) & \(1200\) & \(1750\) & \(450\) \\
        \bottomrule
    \end{tabular}
\end{table}

The QSVT two-qubit gate cost for the heterogeneous preconditioner extension is roughly \(450(2J+1)\). This estimate excludes right hand side factor state preparation \(\widetilde r=F^Tr\) and \(\widetilde m=F^Tm\) (refer to Equation \eqref{eqn:calc_qoi}) and single-qubit QSVT phase rotations. This leads to the following expected two-qubit gate error \(\epsilon_2\) resulting from noise on current NISQ quantum computing devices
\begin{equation}
    \epsilon_2\lesssim\frac{0.1}{450(2J+1)}<\frac{2.2\times10^{-4}}{2J+1}.
    \label{eqn:heterogeneous_required_two_qubit_error}
\end{equation}
where the accumulated QSVT noise level is to remain below \(0.1\). If we consider that the QSVT solver requires \(J=O(10)\) steps then this gives a two-qubit gate error on the order of \(\epsilon_2\approx10^{-5}\). Leading-edge hardware remains above the estimated requirement by one to two orders of magnitude. Recent trapped-ion experiments report an average two-qubit error of approximately \(7.9\times10^{-4}\)~\cite{Hughes2025TrappedIonGates,QuantinuumHelios2025}. This suggests that further hardware improvements are needed before solving our simple \(d=1\) \(L=4\) heterogeneous preconditioning problem becomes feasible.

The heterogeneous algorithm is evaluated without hardware noise and with
\begin{equation}
    \epsilon_2\in\left\{10^{-6},\,10^{-5},\,3\times10^{-5},\,7\times10^{-5}\right\}.
    \label{eqn:heterogeneous_nisq_noise_values}
\end{equation}
At each nonzero noise level we perform \(200\) independent runs with \(10^5\) measurements per run. Noise on both one- and two-qubit gates is simulated with single qubit gate error expressed as \(\epsilon_1=10^{-2}\epsilon_2\).

The QoI is evaluated using the projective norm recovery procedure of \citet[Sec.~7.1]{DeimlPeterseim2024QuantumFEM}. This approach increases the accuracy of the QoI estimate under noisy conditions. Projective QSVT prepares the normalized pseudoinverse states and a second application of the half operator block encoding estimates \(| (D_A^{1/2}C_F)^{+}F^Tr|\) and \(| (D_A^{1/2}C_F)^{+}F^Tm|\). Finally, the inner product of the normalized pseudoinverse states is used to estimate the QoI. The postselection procedure discards many runs in which noise has corrupted the QSVT approximate inverse state, while the subsequent half operator application is much shorter and therefore introduces comparatively fewer additional errors.

The simulation results are illustrated in Figure \ref{fig:heterogeneous_nisq_noise}, where the markers denote the mean QoI estimates and the error bars indicate \(95\%\) confidence intervals. The gray horizontal line represents the exact QoI value of \(0.8295\). Observe that, for this simple 1D hydrological problem, the QoI is the average pressure in each of the 16 cells of the domain.

\begin{center}
\begin{tabular}{@{}cccc@{}}
    \toprule
    Two-qubit error \(\epsilon_2\) & Mean estimate & Relative error & \(95\%\) confidence interval \\
    \midrule
    \(0\) & \(0.8301\) & \(0.0680\%\) & \([0.7735,\,0.8946]\) \\
    \(10^{-6}\) & \(0.8290\) & \(0.0570\%\) & \([0.7687,\,0.8914]\) \\
    \(10^{-5}\) & \(0.8164\) & \(1.5756\%\) & \([0.7600,\,0.8893]\) \\
    \(3\times10^{-5}\) & \(0.7715\) & \(6.9899\%\) & \([0.7135,\,0.8447]\) \\
    \(7\times10^{-5}\) & \(0.6975\) & \(15.9157\%\) & \([0.6384,\,0.7577]\) \\
    \bottomrule
\end{tabular}
\end{center}

For \(J=30\) (results shown above), the solution remains close to the true QoI value through \(\epsilon_2=10^{-5}\), consistent with the estimated allowable two-qubit gate error of Equation \eqref{eqn:heterogeneous_required_two_qubit_error}. At \(\epsilon_2=3\times10^{-5}\), the mean relative error is approximately \(7\%\),  just below the nominal \(0.1\) QSVT error tolerance, whereas substantial degradation begins to occur at \(7\times10^{-5}\). Figure \ref{fig:heterogeneous_nisq_noise} nicely shows that while increasing \(J\) (and therefore the degree of the QSVT Chebyshev polynomial) may improve the noiseless approximate inverse, the resulting greater circuit depth is more sensitive to gate noise \cite{Preskill2018NISQ}. Accordingly, for \(\epsilon_2\geq 10^{-5}\), the \(J=40\) QoI estimates are further from the truth than those obtained with \(J=20\) and \(J=30\).

The heterogeneous circuits are sensitive at gate error rates roughly one to two orders of magnitude below the homogeneous experiment results of \citet[Sec.~7.1]{DeimlPeterseim2024QuantumFEM}. This shift is consistent with two compounding quantum resource increases: the heterogeneous study uses \(J=20,30,40\), an order of magnitude larger than the homogeneous \(J=2,3,4\) solver steps and each heterogeneous block encoding query requires \(\simeq450\) two-qubit gates compared with \(\simeq250\) for the homogeneous circuit, an increase of about \(80\%\).

\subsection{Simulated QSVT Algorithm for the Preconditioned System} \label{sec:qsvt_sim_results}

\begin{figure}[htb]
  \centering
  \includegraphics[width=0.85\textwidth]{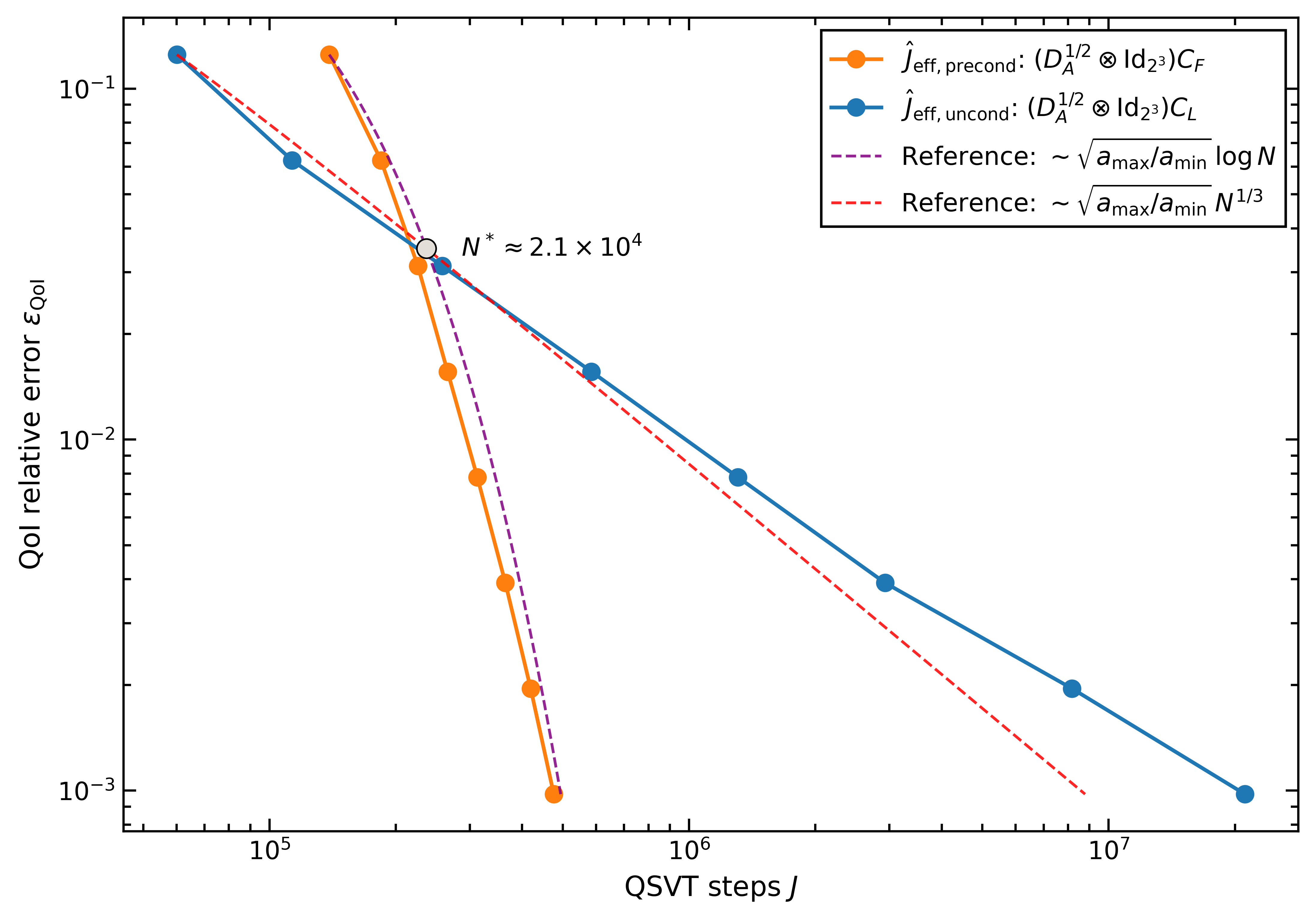}
  \caption{\textbf{3D heterogeneous Poisson equation --- QSVT QoI relative error \(\epsilon_{\mathrm{QoI}}\) vs step count $\boldsymbol{J}$:} Preconditioning yields exponentially faster convergence, scaling as \(\log N\), to small mesh tolerance $\epsilon_{mesh}=\epsilon_{qsvt}$ compared to the unconditioned system, scaling as \(N^{1/3}\). As the mesh is refined from \(L=3,\ldots,10\), the number of unknowns grows from \(N=343\) to \(N=1{,}070{,}599{,}167\), while relative QoI errors remain below \(0.9 \epsilon_{mesh}\). Note that \(N^*\) marks the crossover beyond which \(\log N\) growth is below \(N^{1/3}\) growth. The diffusion coefficient is representative of permeability in a 3D fractal fracture network with eleven dyadic scales and a permeability contrast of \(1.22\times10^6\).
  \label{fig:qsvt_fractal_3d_steps}}
\end{figure}


In Figure~\ref{fig:qsvt_fractal_3d_steps}, we evaluate the QSVT target mesh tolerance \(\epsilon_{\mathrm{mesh}}\) against the number of QSVT solver steps \(J\) required for the 3D heterogeneous Poisson problem induced by a fractal fracture permeability coefficient. In this heterogeneous fracture system, a fine mesh is necessary to resolve the smallest fracture scales and their geometry. The mesh tolerance is taken to be
\begin{equation}
    \epsilon_{\mathrm{mesh}} = h = 2^{-L}
\end{equation}
where \(h\) is the discritization length scale and \(L \in \mathbb{N}\) . Increasing \(L\) simultaneously refines the mesh and increases the number of unknowns according to \(N=(2^L-1)^d \approx (h^{-1})^d\) for \(d=3\) dimensions. In the scaling study we take \(L=3,\ldots,10\), giving corresponding problem sizes from \(N=343\) to \(N=1{,}070{,}599{,}167\). The relative error in the hydrological quantity of interest (QoI) --- average pressure over the domain --- is computed as   
\begin{equation}
    \epsilon_{\mathrm{QoI}}
    =
    \frac{\lvert Q_{\mathrm{QSVT}}-Q_{\mathrm{ref}}\rvert}
         {\lvert Q_{\mathrm{ref}}\rvert}
\end{equation}
and is controlled by \cite{MallikVohralikYousef2020}
\begin{equation}
    \epsilon_{\mathrm{QoI}}
    \;\lesssim\;
    \epsilon_{\mathrm{mesh}}
    +
    \epsilon_{\mathrm{qsvt}}
    \label{eq:qoi_error_decomp}
\end{equation}
where \(Q_{\mathrm{QSVT}}\) is the estimated QoI from the QSVT solve (Equation \eqref{eq:qoi_compute}) and \(Q_{\mathrm{ref}}\) is a high-fidelity physical QoI reference, computed classically and taken as the ground truth. The QSVT solver tolerance \(\epsilon_{\mathrm{qsvt}}\) in Equation \ref{eqn:qsvt_runtime} is chosen to match the mesh tolerance, \(\epsilon_{\mathrm{qsvt}}=\epsilon_{\mathrm{mesh}}\), balancing the two error sources. The quantum linear system (QLS)
solve is performed only to the accuracy supported by the mesh resolution. Choosing a smaller QSVT tolerance would increase the QSVT polynomial degree and hence the quantum resource requirements, but would not improve the QoI beyond the error already introduced by the finite mesh discretization.

The results, illustrated in Figure \ref{fig:qsvt_fractal_3d_steps}, demonstrate a strong separation between the preconditioned and unconditioned half operator systems. For the preconditioned system, the relevant QSVT solver step \(J\) scaling is
\begin{equation}
    \kappa_{\mathrm{eff,precond}}\Big(U_{\scalebox{0.9}{\(\textstyle(D_A^{1/2} \otimes \mathrm{Id}_{2^3}) C_F\)}}\Big) =
    O\Big(\sqrt{\frac{a_{\max}}{a_{\min}}}\,\log N\Big). \label{eqn:kappa_eff_precond}
\end{equation}
Whereas for the unconditioned system the observed \(J\) scaling is consistent with
\begin{equation}
    \kappa_{\mathrm{eff,uncond}}\Big(U_{\scalebox{0.9}{\(\textstyle(D_A^{1/2} \otimes \mathrm{Id}_{2^3}) C_L\)}}\Big) = O\Big(\sqrt{\frac{a_{\max}}{a_{\min}}}\,N^{1/3}\Big). \label{eqn:kappa_eff_uncond}
\end{equation}

Recall that (Section \ref{sec:rep_3d_fn}) the QSVT solve, together with the QoI computation, produces a quantum state with the QoI \(Q_{QSVT}\) encoded as a qubit amplitude. As demonstrated by \citet{KathEtAl2025PredictingFlow}, this output can be connected with other quantum algorithms such as quantum amplitude estimation \cite{Brassard2002AmplitudeEstimation} (QAE) for uncertainty quantification (UQ); refer to Section \ref{sec:disc}. 


For fixed dimension \(d=3\) and fracture coefficient contrast, the proposed BPX frame preconditioned system of \citet{DeimlPeterseim2024QuantumFEM} replaces the \(O(N^{1/3})\) query complexity of the unconditioned system with an \(O(\log N)\) complexity for the preconditioned system. This leads to an exponential improvement in the system size \(N\) dependence of the QSVT step count \(J\) for the preconditioned system. For UQ, this quantum speedup can be combined with the quadratic sampling advantage of QAE over classical Monte Carlo (MC) methods when estimating the expected value of a hydrological QoI \cite{Montanaro2015QuantumSpeedup}.



\begin{table}[H]
\normalsize
\centering
\setlength{\tabcolsep}{3pt}
\begin{tabular}{ccccccc}
\toprule
$a_{\max}/a_{\min}$
& $\kappa_{\mathrm{pre}}(Y_F)$
& $\widetilde{\gamma}(U_{Y_F})$
& $\kappa_{\mathrm{eff,pre}}(U_{Y_F})$
& $J_{\mathrm{eff,pre}}$
& $J_{\mathrm{eff,un}}/J_{\mathrm{eff,pre}}$
& QoI relative error \\
\midrule
$1.22\times10^1$
& $4.559$
& $18.97$
& $86.50$
& $1295$
& $76.4$
& $\approx 0.9\,\epsilon_{\mathrm{mesh}}$ \\

$1.22\times10^3$
& $38.59$
& $18.97$
& $732.2$
& $13226$
& $56.4$
& $\approx 0.9\,\epsilon_{\mathrm{mesh}}$ \\

$1.22\times10^6$
& $1096$
& $18.97$
& $20794$
& $475813$
& $44.4$
& $\approx 0.9\,\epsilon_{\mathrm{mesh}}$ \\
\bottomrule
\end{tabular}
\caption{
Preconditioned QSVT scaling at the largest mesh
level, $L=10$, with $N=1{,}070{,}599{,}167$ unknowns and
$\epsilon_{\mathrm{qsvt}}=\epsilon_{\mathrm{mesh}}=2^{-10}=9.766\times 10^{-4}$.
In this table, $\widetilde{\gamma}(U_{Y_F})$ is the total block encoding
subnormalization factor, taken as the contrast robust bound
$\sqrt{4\,3^{d-1}L}=6\sqrt{L}$ following from Proposition~\ref{prop:FTSF_bounds}, and
$\kappa_{\mathrm{eff,pre}}(U_{Y_F})
=\widetilde{\gamma}(U_{Y_F})\kappa_{\mathrm{pre}}(Y_F)$.
The ratio $J_{\mathrm{eff,un}}/J_{\mathrm{eff,pre}}$ quantifies the
reduction in QSVT solver steps provided by preconditioning. The corresponding
QSVT polynomial degree and number of block encoding uses are
$2J_{\mathrm{eff,pre}}+1$.
\label{tbl_qsvt_contrast_1_3_6}
}
\end{table}

For moderate coefficient contrasts, as illustrated in Table
\ref{tbl_qsvt_contrast_1_3_6}, the improvement is substantial. Note that the subnormalization factors \(\widetilde{\gamma}(U_{Y_F})\) reported in Table \ref{tbl_qsvt_contrast_1_3_6} are worst case upper bounds (the square root of Equation \eqref{eqn:sub_norm_b_precond}), \(\widetilde{\gamma}(U_{Y_F})\le6\sqrt{L}\), so the corresponding \(\kappa_{\mathrm{eff,pre}}(U_{Y_F})\) and \(J_{\mathrm{eff,pre}}\) values are conservative estimates. At contrast \(1.22\times10^1\), the largest grid case \(N=1.071\times 10^9\) reaches
\(\epsilon_{\mathrm{mesh}}=9.766\times 10^{-4}\) with only
\(J_{\mathrm{eff,precond}}=1295\) preconditioned QSVT steps, a factor
of \(76.4\) fewer than estimated for the unconditioned half operator.
At contrast \(1.22\times10^3\), the preconditioned count increases to
\(J_{\mathrm{eff,precond}}=13226\), while the reduction relative to
the estimated unconditioned count is a factor of \(56.4\). Over the
same contrast range, \(\kappa_{\mathrm{pre}}(Y_F)\) increases from \(4.559\)
to \(38.59\), while \(\widetilde{\gamma}(U_{Y_F})=18.97\) is independent of the contrast, yielding
\(\kappa_{\mathrm{eff,pre}}(U_{Y_F})=86.50\) and
\(732.2\), respectively. The corresponding QoI relative
errors are \(\approx0.9\epsilon_{\mathrm{mesh}}\),
respectively, both below the target mesh tolerance. These results indicate that choosing
\(\epsilon_{\mathrm{qsvt}}\sim\epsilon_{\mathrm{mesh}}\) keeps the
QSVT QoI error below the mesh tolerance and avoids oversolving
the discretized system.

For contrast \(1.22\times10^6\) (refer to Table
\ref{tbl_qsvt_contrast_1_3_6}), the same favorable \(N\) scaling trend
is still present, but the total resource requirements increase sharply
due to coefficient contrast. At the largest grid,
\(\kappa_{\mathrm{pre}}(Y_F)=1096\) and
\(\widetilde{\gamma}(U_{Y_F})=18.97\), yielding
\(\kappa_{\mathrm{eff,pre}}(U_{Y_F})=20794\). The preconditioned QSVT
step count is \(J_{\mathrm{eff,precond}}=475813\), a factor of
\(44.4\) lower than the estimated unconditioned count. Although the
preconditioned system remains significantly cheaper than the
unconditioned system in step count, these results demonstrate that the contrast dependent
prefactor \(\propto\sqrt{a_{\max}/a_{\min}}\) of \(\kappa_{\mathrm{pre}}(Y_F)\) becomes the main source of cost for
extremely heterogeneous fracture networks, while the block encoding
subnormalization factor \(\widetilde{\gamma}(U_{Y_F})\) does not grow with the contrast.

\subsection{Quantum Resource Requirements}
\label{sec:qrc_wall_clock}

In this section we investigate the resource requirements associated with the block encodings of \(D_A^{1/2}\), \(C_F\) and the heterogeneous preconditioned half operator \(Y_F\) in terms of qubit registers and elementary gate counts. The overall quantum and classical computational complexity is analyzed for a single QoI evaluation. For the following cost estimates, we consider \(d=3\) and the corresponding discretized system size \(N=(2^L-1)^3\) where \(L\in\mathbb{N}\) is the finest mesh refinement level, so that \(L=O(\log N)\).

\subsubsection{Logical Qubits Used for the Block Encoding of \texorpdfstring{\(Y_F\)}{}}

We define
\begin{equation}
q_{\ell}\equiv \left\lceil \log_2 L \right\rceil,
\qquad
q_c\equiv \left\lceil \log_2(2L+2) \right\rceil
\end{equation}
where \(q_{\ell}\) is the number of qubits required to select one of the
\(L\) BPX refinement levels and \(q_c\) encodes the \(2L+2\) permeability
classes of the permeability coefficient. The three spatial indices
\(|j_1\rangle,|j_2\rangle,|j_3\rangle\) each require \(L\) qubits on the finest grid, giving \(3L\) spatial address qubits.

For the block encoding of the fractal fracture permeability field \(D_A^{1/2}\) for \(d=3\), illustrated in Figure \ref{fig:block_encoding_DA}, the logical registers are
\begin{equation}
n(U_{D_A^{1/2}})
=
\underbrace{3L}_{|j\rangle
=
|j_1\rangle|j_2\rangle|j_3\rangle}
+
\underbrace{q_c}_{|c\rangle}
+
\underbrace{w_A(L)}_{\text{classifier work}}
+
\underbrace{1}_{|q_A\rangle}
=
O(L)
=
O(\log N).
\end{equation}
The register \(|c\rangle\) stores the permeability category, \(|q_A\rangle\) is the coefficient signal qubit used to encode the corresponding value of \(D_A^{1/2}\) and \(w_A(L)=q_c+3+w_{\mathrm{scr}}(L)\) denotes the clean workspace which includes the reusable clean scratch bank of the classifier \(w_{\mathrm{scr}}(L)=O(L)\).

For \(U_{C_F}\), the preconditioner construction additionally requires the
local \(Q_1\) index \(|k\rangle\) (which labels the local finite element basis functions within each cell), gradient direction index \(|s\rangle\), BPX level index \(|\ell\rangle\) and projected helper register \(|g\rangle\). For \(d=3\), these require \(3\), \(2\), \(q_{\ell}\), and \(3\) qubits, respectively. The complete
block encoding therefore uses
\begin{equation}
n(U_{C_F})
=
\underbrace{3L}_{|j\rangle}
+
\underbrace{3}_{|k\rangle}
+
\underbrace{2}_{|s\rangle}
+
\underbrace{q_{\ell}}_{|\ell\rangle}
+
\underbrace{3}_{|g\rangle}
+
\underbrace{w_{F_C}(L)}_{\text{reusable BE work}}
+
\underbrace{1}_{|q_{\Pi}\rangle}
=
O(L)
=
O(\log N)
\end{equation}
where \(|q_{\Pi}\rangle\) is the projector/QSVT signal qubit and
\(w_{F_C}(L)\) is the maximum of the reusable
\(U_{C_F}\), domain projector and image projector workspaces.

Leading up to the block encoding of the 3D heterogeneous preconditioned half operator
\begin{equation}
Y_F
=
\left(D_A^{1/2}\otimes \mathrm{Id}_{2^3}\right)C_F,\qquad C_F=C_L F
\end{equation}
which shares the spatial address register between \(U_{D_A^{1/2}}\) and \(U_{C_F}\); the \(3L\) coordinate qubits are consequently not duplicated. The
coefficient signal extends the \(U_{C_F}\) embedding by one qubit, while the
clean query and projector workspaces are again reused. Yielding
\begin{equation}
n(U_{Y_F})
=
\underbrace{3L}_{|j\rangle}
+
\underbrace{3}_{|k\rangle}
+
\underbrace{2}_{|s\rangle}
+
\underbrace{q_{\ell}}_{|\ell\rangle}
+
\underbrace{3}_{|g\rangle}
+
\underbrace{1}_{|q_A\rangle}
+
\underbrace{w_{Y_F}(L)}_{\text{shared work}}
+
\underbrace{1}_{|q_{\Pi}\rangle}
=
O(L)
=
O(\log N).
\end{equation}
The reusable workspace is \(
w_{Y_F}(L)
=
\max\left\{
w_{C_F}(L),
w_{D_A^{1/2}}(L),
w_{\mathrm{dom}}^{(Y_F)}(L),
w_{\mathrm{img}}^{(Y_F)}(L)
\right\}
=
O(L)
\)
so that the logical qubit count reflects the peak workspace requirement
rather than simultaneous allocation of all ancillas.

\subsubsection{Logical Gates Used for the Block Encoding of \texorpdfstring{\(Y_F\)}{}}

We next consider the logical gate cost of a single block encoding query.
Circuits are synthesized in the Clifford+\(T\) basis \(\{\mathrm{CX},H,S,S^\dagger,T,T^\dagger\}\).\footnote{Note that circuit gate counts are summarized as follows: \(T\) gates \(\in \{T,T^\dagger\}\) and Clifford gates \(\in\{H,S,S^\dagger,CX\}\).} Under this basis, the Toffoli type logic and rotations underlying the construction of the \(U_{D_A^{1/2}}\) and \(U_{C_F}\) circuits, contribute \(T\), CX,
\(H\) and \(S\) gates.

For \(U_{D_A^{1/2}}\), each cell in the discretized domain has an associated permeability category computed reversibly from the spatial address \(|j\rangle\) into \(|c\rangle\), which controls the coefficient rotation on \(|q_A\rangle\), followed by uncomputation. Decomposing its gate cost in terms of primary operations
\begin{equation}
G(U_{D_A^{1/2}})
=
G_{\mathrm{pred}}
+
G_{\mathrm{cmp}}
+
G_{\mathrm{rot}}
+
G_{\mathrm{uncomp}}
=
O(L^2)
=
O\!\left((\log N)^2\right)
\end{equation}
corresponding to the dyadic predicates (Boolean tests on coordinate bits that identify whether a cell lies within a fracture segment at a particular power-of-two scale \(2^{-\ell}\)), category and \(z\)-comparisons, coefficient rotations and uncomputation.

The fractal fracture permeability field contains \(2L+2\) coefficient classes which classify horizontal and vertical fractures at every level: one background rotation and up to \(2L+1\) class dependent corrections, each requiring a category predicate and folded-\(z\) threshold comparison. The predicates are implemented with linear size clean ancilla CX, CCX and RCCX networks requiring \(O(L)\) qubits. Thus \(O(L)\) classes each require \(O(L)\) reversible logic predicate gates, resulting gate counts which scale as \(O(L) \cdot O(L) = O(L^2)\). Additionally, the \(z\)-fold/unfold comparisons requires \(2(L-1)\) CX gates.

For \(U_{C_F}\), \(|\ell\rangle\) selects the BPX refinement level, while
\(|k\rangle\), \(|s\rangle\), and \(|g\rangle\) encode the local \(Q_1\)
basis index, gradient direction and projected helper variables. Gate costs can therefore be expressed as
\begin{equation}
G(U_{C_F})
=
G_{\mathrm{idx}}
+
G_{\mathrm{tr}}
+
G_{\mathrm{lev}}
=
O(L^2)
=
O\!\left((\log N)^2\right).
\end{equation}
where \(G_{\mathrm{idx}}\), \(G_{\mathrm{tr}}\), and \(G_{\mathrm{lev}}\)
denote the gate costs associated with index/coarsening arithmetic,
level transfer operations and level dependent control, respectively. The dominant contribution is the controlled increment in the
index/coarsening operation. Each of the \(d\) independent spacial coordinate \(L\) qubit registers contain
\begin{equation}
(L-1)(L-2)\ \mathrm{RCCX}
+
(L-1)\ \mathrm{CCX}
+
1\ \mathrm{CX}
\end{equation}
yielding \(O(L^2)\) Clifford+\(T\) gates per coordinate and \(O(dL^2)=O(L^2)\) gates overall for fixed dimension \(d=3\). Hadamard gates also appear explicitly in the \(U_{C_F}\) construction: they prepare and interfere the local \(Q_1\) branches in \(|k\rangle\) and contract the BPX level register \(|\ell\rangle\). The transfer circuit contains \(O(L)\) adjacent level stages with \(O(\log L)\) cost level comparisons, giving \(O(dL\log L)=O(L\log L)\) gates for \(d=3\).

For the block encoding of the 3D heterogeneous half operator \(Y_F=\left(D_A^{1/2}\otimes \mathrm{Id}_{2^3}\right)C_F\), \(U_{D_A^{1/2}}\) and \(U_{C_F}\) share the spatial register \(|j\rangle\). The total single query gate cost is
\begin{equation}
\begin{aligned}
G(U_{Y_F})
&=
\underbrace{G(U_{C_F})}_{O(L^2)}
+
\underbrace{G(U_{D_A^{1/2}})}_{O(L^2)}
+
\underbrace{G(\Pi_{\mathrm{dom}}^{(Y_F)})}_{O(L)}
+
\underbrace{G(\Pi_{\mathrm{img}}^{(Y_F)})}_{O(\log L)}
=
O(L^2)
=
O\!\left((\log N)^2\right).
\end{aligned}
\end{equation}
The complete block encoding of \(Y_F\) uses the domain and image projectors inherited from \(U_{C_F}\), extended by the additional coefficient signal condition \(|q_A\rangle = |0\rangle\).

\begin{figure}[htb]
  \centering
  \includegraphics[width=0.95\textwidth]{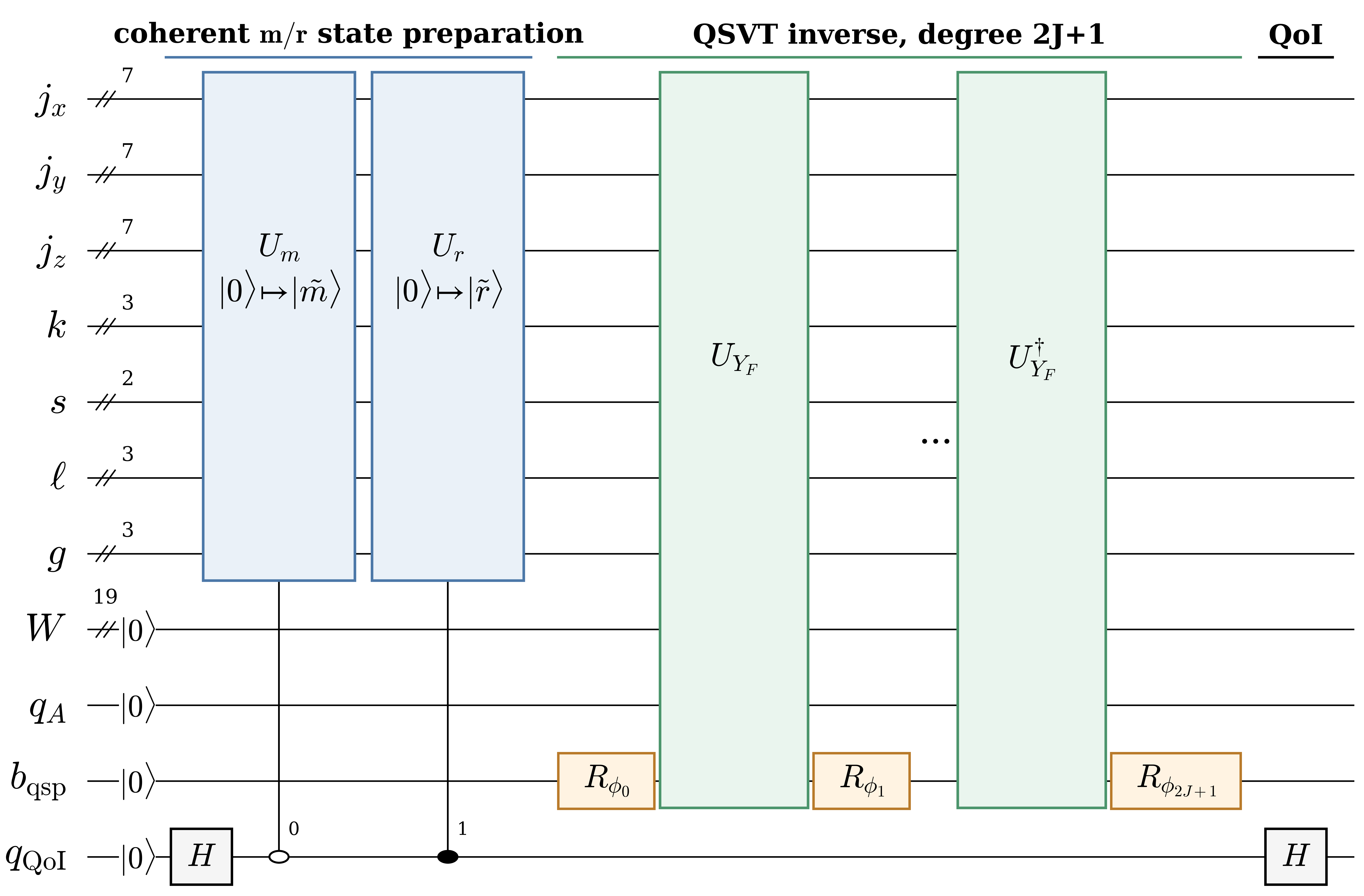}
    \caption{\textbf{QoI computation workflow --- coherent state preparation \(\to\) QSVT:} Quantum circuit for the coherent evaluation of the hydrological QoI \((Y_F^+\widetilde m)^T(Y_F^+\widetilde r)=m^Tc\) using the heterogeneous BPX preconditioned half operator \(Y_F\), shown for \(d=3\) and \(L=7\).} 
  \label{fig:compute_single_qoi}
\end{figure}

\subsubsection{Resources Requirements for a Single QoI Evaluation}
\label{sec:fem_complex}

Figure~\ref{fig:compute_single_qoi}
summarizes the complete QoI calculation for \(m\neq r\). The registers \(\lvert j_x\rangle\), \(\lvert j_y\rangle\), and
\(\lvert j_z\rangle\) encode the spatial indices, while the signal ancilla
\(\lvert q_A\rangle\) encodes the heterogeneous \(D_A^{1/2}\) coefficient
through its \(\lvert 0\rangle\) amplitude. The QSVT signal qubit
\(\lvert b_{\mathrm{qsp}}\rangle\), initialized in \(\lvert 0\rangle\),
supports the phase rotations whose projected \(\lvert 0\rangle\) block
realizes the polynomial approximation to \(Y_F^+\). The
branch qubit \(|q_{\mathrm{QoI}}\rangle\) coherently selects the
\(\widetilde m\) and \(\widetilde r\) branches preparing
\(\frac{1}{\sqrt{2}}(|0\rangle|\widetilde m\rangle+|1\rangle|\widetilde r\rangle)\),
where \(\widetilde m=F^Tm\) and \(\widetilde r=F^Tr\), after which the
composed block encoding \(U_{Y_F}\) of
\(Y_F=(D_A^{1/2}\otimes\mathrm{Id}_{2^3})C_F\) is applied. Under the
reusable work assumptions of the preceding block encoding qubit and gate analysis, the complete QSVT circuit requires \(O(\log N)\) logical qubits.


QSVT approximates \(Y_F^+\) using a degree \(2J+1\) Chebyshev polynomial, where the number of solver steps \(J=O(\sqrt{a_{\max}/a_{\min}}(\log N)^2)\).\footnote{This scaling follows directly from Equation \eqref{eqn:qsvt_runtime} with \(\kappa_{\mathrm{eff}}=\sqrt{a_{\max}/a_{\min}}\log N\) (Equation \eqref{eqn:kappa_eff_precond_full}) and the simplifying assumption \(\polylog(\kappa_{\mathrm{eff}}/\epsilon_{\mathrm{qsvt}})\approx\log N\).} QSVT acts coherently on both branches to produce \(\frac{1}{\sqrt{2}}(|0\rangle|Y_F^+\widetilde m\rangle
+|1\rangle|Y_F^+\widetilde r\rangle)\). A final Hadamard on \(|q_{\mathrm{QoI}}\rangle\) converts the overlap \((Y_F^+\widetilde m)^T(Y_F^+\widetilde r)=m^Tc\) into a measurable branch qubit probability difference. Since one \(Y_F\) query costs \(O((\log N)^2)\) the total  hydrogeologic QoI gate cost is
\begin{equation}
\underbrace{O\!\left(\sqrt{\frac{a_{\max}}{a_{\min}}}(\log N)^2\right)}_{2J+1}
\underbrace{O((\log N)^2)}_{\mathrm{gates/BE}}
=
O\!\left(\sqrt{\frac{a_{\max}}{a_{\min}}}(\log N)^4\right).
\end{equation}
Importantly, circuit depth is not used for the asymptotic QoI resource estimate because achievable depth depends strongly on circuit scheduling, hardware connectivity and compilation.



The QSVT phase factors are generated classically as preprocessing (refer to Section \ref{sec:qc_precond}). Using the \(O(d_{\mathrm{QSVT}}\log^2 d_{\mathrm{QSVT}})\) phase factor algorithm of \citet{NiSarkarYingLin2025InverseNLFFT}, with
\(d_{\mathrm{QSVT}}=2J+1\), provides an estimate of angle generation complexity, leading to quantum and classical resource costs which scale as
\begin{equation}
\underbrace{O(\log N)}_{\mathrm{logical\ qubits}},
\qquad
\underbrace{O\!\left(\sqrt{\frac{a_{\max}}{a_{\min}}}(\log N)^4\right)}_{\mathrm{quantum\ QoI\ gates}},
\qquad
\underbrace{\widetilde{O}\!\left(\sqrt{\frac{a_{\max}}{a_{\min}}}(\log N)^2\right)}_{\mathrm{classical\ phase\ generation}}
\end{equation}
where \(\widetilde{O}\) suppresses the \(\log^2 d_{\mathrm{QSVT}}\) term of the phase factor algorithm. While the logical qubit width remains logarithmic in system size \(N\), quantum resource complexity is determined by repeated QSVT queries to the \(Y_F\) block encoding, while classical angle generation cost follows a square root dependence on permeability contrast \(a_{\max}/a_{\min}\) and polylogarithmic dependence on \(N\). Large heterogeneous fracture contrasts can consequently govern both quantum and classical QoI resource requirements.

\begin{figure}[htb]
  \centering
  \includegraphics[width=0.85\textwidth]{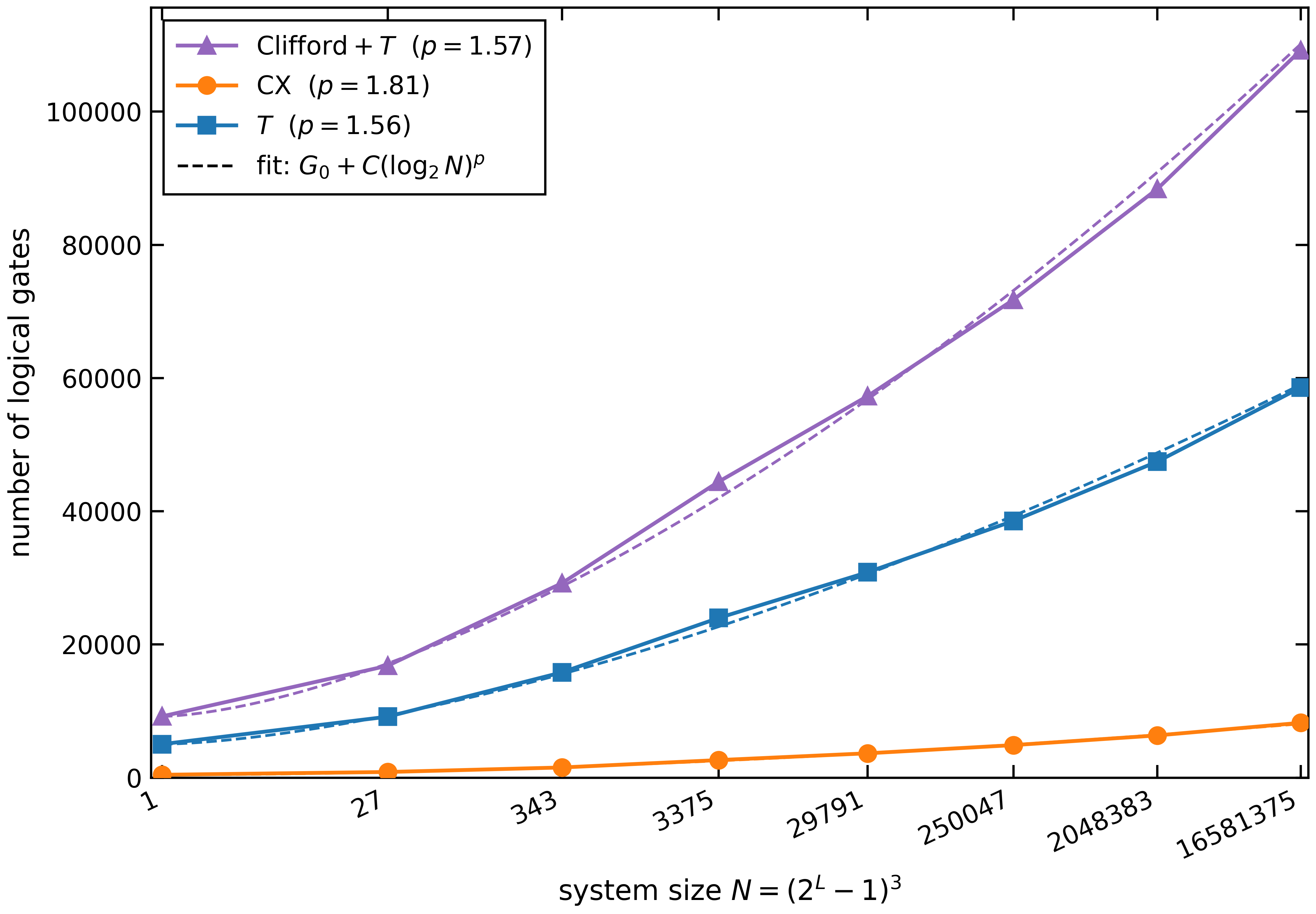}
    \caption{\textbf{Block encoding gate count vs system size \(\boldsymbol{N}\) for the heterogeneous preconditioned half operator \(\boldsymbol{Y_F}\):}  Logical gate counts for a single \(Y_F\) block encoding query in \(d=3\) for \(L=1,\ldots,8\), with \(N=(2^L-1)^3\). Total Clifford+\(T\), CX, and \(T\) gate counts follow shifted log power fits --- $G = G_0 + C(\log_2 N)^p$ --- consistent with the expected \(O((\log N)^2)\) scaling.} 
  \label{fig:YF_gate_counts_d3}
\end{figure}

To concretely assess gate counts for a single block encoding query \(Y_F\), Figure \ref{fig:YF_gate_counts_d3} shows the number of logical gates required in the Clifford+\(T\) basis for \(d=3\) as the discretized system mesh is refined from \(L=1,\dots,8\). It is worth noting that quantitatively the expected \(O((\log N)^2)\) block encoding cost of \(Y_F\) is supported by the fitted Clifford+\(T\) count exponent \(p=1.57\) of the scaling study. For \(d=3\) and \(L=7\), \(N=2{,}048{,}383\) and the \(Y_F\) resource requirements are 54 logical qubits, \(\simeq47{,}450\) \(T\) gates, \(\simeq6{,}350\) CX gates and \(\simeq40{,}950\) Clifford gates per query. \(T\) gate counts are further expressed as
\begin{equation}
\underbrace{G_T(U_{Y_F})}_{\mathrm{T~gates/query}}
\simeq
\underbrace{22{,}050}_{G_T(U_{D_A^{1/2}})}
\quad+\quad
\underbrace{23{,}550}_{G_T(U_{C_F})}
\quad+
\underbrace{1{,}850}_{G_T(\Pi_{\mathrm{dom/img}}^{(U_{Y_F})})}
\simeq
47{,}450
\end{equation}

For a fractal fracture permeability field contrast of \(a_{\max}/a_{\min}\simeq1.22\times10^6\)
where \(\epsilon_{\mathrm{qsvt}}=\epsilon_{\mathrm{mesh}}=2^{-7}\) and the coefficient conditioning estimate is \(\kappa_{\mathrm{precond}}(Y_F)=\sqrt{a_{\max}/a_{\min}}\,(\log_2N)^{1/2}\) (Equation \ref{eqn:kappa_eff_precond_full}) and the subnormalization bound is \(\tilde{\gamma}(U_{Y_F})\le6\sqrt{L}\simeq15.9\) (Section \ref{sec:eff_cn_half_operator}), using Equation \ref{eqn:qsvt_KJ_methods} to evaluate \(J,K\) gives

\begin{equation}
\kappa_{\mathrm{eff},\mathrm{precond}}(U_{Y_F})\simeq8.03\times10^4,\quad J\simeq1.81\times10^6,\quad K\simeq1.04\times10^{11},\quad d_{\mathrm{QSVT}}=2J+1.
    \label{eqn:d_3_L_7_qrr}
\end{equation}

With \(2J+1\simeq3.63\times10^6\), the resulting total QoI gate count is
\begin{equation}
\underbrace{(2J+1)}_{\mathrm{QSVT}}
\underbrace{G_T(U_{Y_F})}_{\mathrm{T~gates/query}}
\simeq
1.7\times10^{11}\;T\text{ gates}
\end{equation}
where logical \(T\) gates are reported because they are the primary fault-tolerant resource cost. Classical QSVT phase generation complexity scales with the polynomial degree as \(O(d_{\mathrm{QSVT}}\log^2 d_{\mathrm{QSVT}})\simeq8.3\times10^{8}\)  in this case. This demonstrates that, although individual block encoding queries scale
polylogarithmically with \(N\), large fracture permeability contrasts substantially increase the overall quantum and classical QoI resource requirements.

\subsection{Execution Time for Computing a Hydrological QoI}
\label{sec:exc_time_q_vs_cl}

To compare quantum and classical hardware runtimes directly, consider the resource estimates for the representative geophysical problem shown in Figure \ref{fig:YF_gate_counts_d3} for \(d=3\) and \(L=7\). For a classical reference, we analyze a coefficient aware BPX preconditioner for
3D Darcy flow in a fractured heterogeneous medium. The classical solver computes the QoI for the 3D heterogeneous Poisson equation (Equation \eqref{eqn:ssd_pde}) investigated in this study, where the diffusion coefficient is represented by the scalar fractal fracture permeability field illustrated in Figure \ref{fig:3dfnstack}. For a system matrix of size \(N=2{,}048{,}383\) with permeability contrast
\(a_{\max}/a_{\min}=1.22\times10^6\), our coefficient weighted BPX-preconditioned PCG/Lanczos--Gauss physical QoI reference solver required 80 iterations and approximately \(4.4~\mathrm{s}\) using readily available hardware.


For the same quantum QoI calculation, a fault tolerant (employing error correcting codes to ensure logical operations are performed reliably despite errors) wall clock estimate can
be obtained from the \(1.7\times10^{11}\) logical \(T\) gate and 54 qubit resource estimate. Using
the experimentally demonstrated \(1.1~\mu\mathrm{s}\) surface code cycle time reported by Google Quantum AI~\cite{GoogleQAI2025QEC} and a cost
of approximately \(10\) quantum error correction (QEC) cycles per logical \(T\) operation gives
\begin{equation}
t_{\mathrm{QoI}}
\sim
\underbrace{1.7\times10^{11}}_{\mathrm{logical}\ T\ \mathrm{gates}} \;
\underbrace{10}_{\mathrm{QEC\ cycles}/T} \;
\underbrace{1.1\times10^{-6}\ {\rm s}}_{\mathrm{time/QEC\ cycle}}
\simeq
1.9\times10^6~\mathrm{s}
\simeq
22~\mathrm{days}.
\end{equation}
This estimate places the computation on the order of
weeks. Logical magic state (a specially prepared quantum state used to implement a \(T\) gate) distillation has been demonstrated experimentally~\cite{SalesRodriguez2025MagicState},
providing an important hardware milestone toward implementing the \(T\) gate
operations assumed here. Nevertheless, current fault tolerant prototypes do not yet provide the logical qubit count, error suppression or magic state throughput required to execute such a calculation \cite{ZhouCainLukin2025}. Classical QSVT preprocessing is comparatively small: \citet{Elenewski2026NMR} report that cutting edge phase generation algorithms can refine approximately \(10^6\) phases in roughly one minute on conventional classical hardware. The
\(d_{\mathrm{QSVT}}\simeq3.63\times10^{6}\) angle sequence needed for this problem calls for about \(4~\mathrm{minutes}\) to synthesize.

The much larger quantum wall clock time reflects, in part, that the quantum
BPX frame preconditioner is not coefficient aware and therefore retains
coefficient induced
\(\sqrt{a_{\max}/a_{\min}}\) dependence. In contrast, the classical BPX multigrid
preconditioner is coefficient aware and can strongly suppress this contrast
dependence. Improved quantum preconditioners robust to permeability field heterogeneity, together with advances in
fault tolerant hardware and magic state throughput, could reduce the projected quantum execution time by orders of
magnitude.

\subsection{Discussion}
\label{sec:disc}

\begin{figure}[htb]
  \centering
  \includegraphics[width=0.85\textwidth]{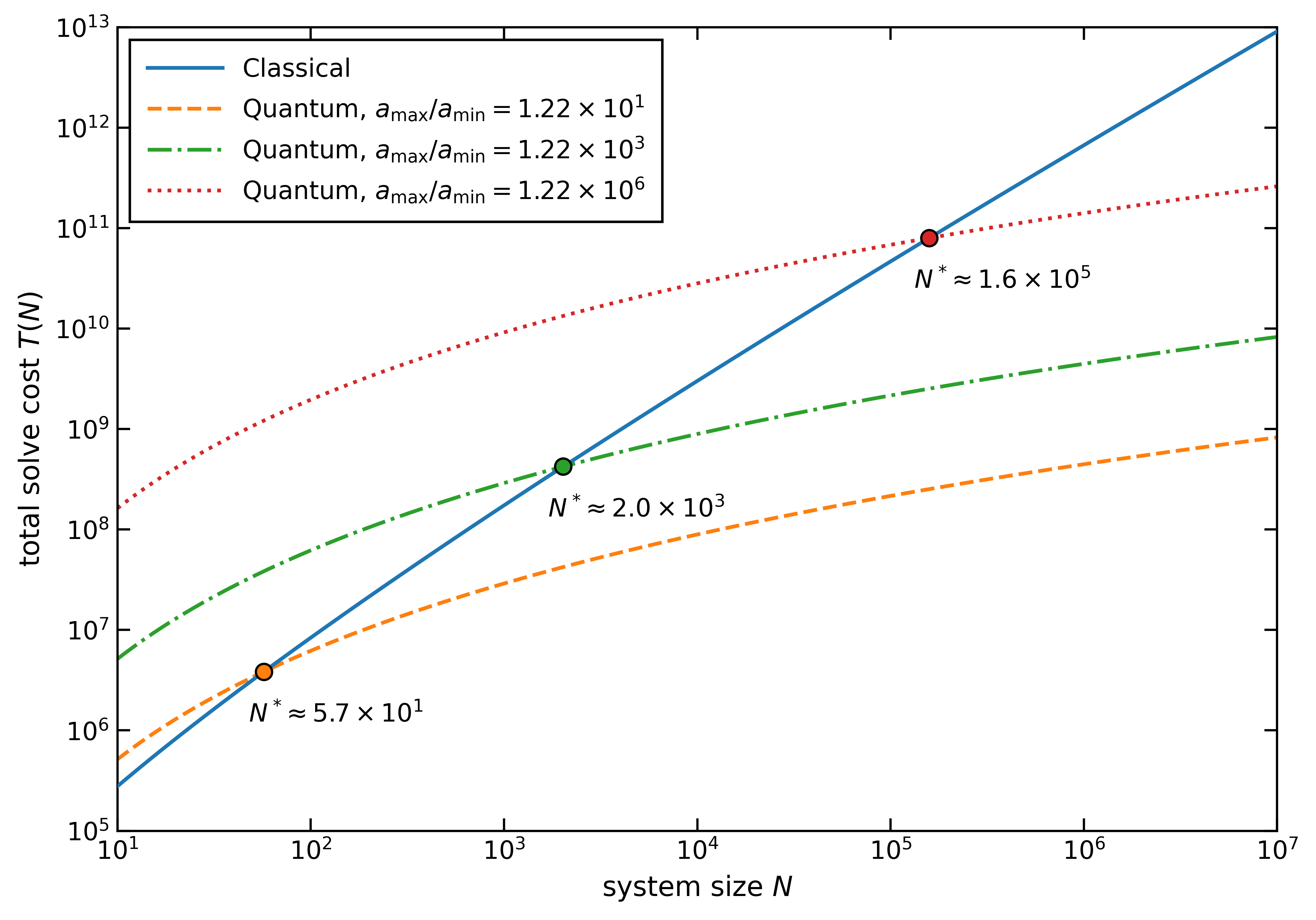}
    \caption{\textbf{Total classical vs quantum linear system solve costs as functions of system size \(\boldsymbol{N}\):} The classical cost is modeled as \(T_{\mathrm{cl}}=C_{\mathrm{cl}}N\log N\log(1/\epsilon)\), while the quantum cost is modeled as \(T_{\mathrm{q}}=C_{\mathrm{q}}(\log N)^p\log N\log(1/\epsilon)\), with \(C_{\mathrm{cl}}=O(1)\), \(C_{\mathrm{q}}=O(\sqrt{a_{\max}/a_{\min}})\) and \(p=2\). Results are shown for permeability contrasts \(a_{\max}/a_{\min}=1.22\times10^1\), \(1.22\times10^3\) and \(1.22\times10^6\), using solver tolerance \(\epsilon_{\mathrm{solver}}=\epsilon_{\mathrm{mesh}}\). The circles mark the crossover points \(N^*\), where the classical and quantum costs are equal. Increasing permeability contrast raises the quantum cost and shifts the crossover to larger system sizes.} 
  \label{fig:classical_vs_quantum_cost}
\end{figure}

Fine mesh resolution is often necessary to capture the multiscale geometry of complex fracture networks, especially near percolation thresholds where small and intermediate fractures can determine connected flow pathways and hydrological QoI. This motivates applying QSVT to discretized fracture flow problems whose degrees of freedom grows rapidly under refinement, with \(N \approx (1/\epsilon_{\mathrm{mesh}})^{3}\) where \(\epsilon_{\mathrm{mesh}} \to 0\) in three dimensions. Crucially, \(N\) must be large to resolve the fracture scales, not for convergence alone. The preconditioned exponential improvement in \(N\) dependence is therefore realized because \(N\) is determined by this large pre-asymptotic resolution condition rather than QoI accuracy requirements.

The QSVT results show that BPX frame preconditioning of \citet{DeimlPeterseim2024QuantumFEM} substantially improves the dependence of the solver step count \(J\) on problem size \(N\). For fixed fracture coefficient contrast, the total QLS solve cost of unconditioned half operator \(Y_L=(D_A^{1/2} \otimes \mathrm{Id}_{2^3}) C_L\) follows the expected \(O(\polylog N) \times  O(N^{1/3})\) scaling in three dimensions, while the preconditioned half operator \(Y_F=(D_A^{1/2} \otimes \mathrm{Id}_{2^3}) C_F\) scales approximately as \(O(\polylog N) \times O(\log N) \). Note that the first polylogarithmic term in \(N\) is the cost associated with oracle queries to block encodings for the unconditioned and preconditioned systems respectively. The second term reflects the required QSVT circuit depth to solve the QLS. Thus, relative to the unconditioned quantum solve, preconditioning gives an exponential improvement in the \(N\) dependence of \(J\) (refer to Section \ref{sec:fem_complex}).


It should be emphasized that, once computed, a hydrological QoI (encoded as a qubit amplitude) can either be measured directly or employed for UQ using QAE. Uncertainty quantification allows for estimating the expected effective permeability or average pressure, over a statistical ensemble of fracture networks (a collection of different fracture network realizations representing variability in fracture geometry, connectivity and permeability). The geophysical problem regime under investigation necessitates a highly refined mesh to resolve the small scale fracture lengths and intricate geologic network structure that is independent of the desired extraction accuracy, which can lead to
\begin{equation}
    \frac{1}{\epsilon_{\mathrm{ext}}},
    \frac{1}{\epsilon_{\mathrm{UQ}}}
    \ll
    \frac{1}{\epsilon_{\mathrm{mesh}}}
    \approx N^{1/3}.
\end{equation}
The number of QoI circuit evaluations required to estimate a flow related QoI to within an additive extraction error of \(\epsilon_{\mathrm{ext}}\), or a UQ sampling error of \(\epsilon_{\mathrm{UQ}}\), scales as \(O(1/\epsilon_{\mathrm{ext}}) \ll O(N^{1/3})\) and \(O(1/\epsilon_{\mathrm{UQ}}) \ll O(N^{1/3})\) respectively. UQ combines the potential exponential speedup of the preconditioned QSVT QoI solve with a quadratic improvement in sampling complexity over classical methods. Specifically, QAE uses \(O(1/\epsilon_{\mathrm{UQ}})\) quantum QoI oracle queries compared with \(O(1/\epsilon_{\mathrm{UQ}}^2)\) classical Monte Carlo samples \cite{KathEtAl2025PredictingFlow,Montanaro2015QuantumSpeedup}.


Using a simplified scaling model to compare classical and quantum linear system solve costs, as shown in Figure~\ref{fig:classical_vs_quantum_cost}, we take the preconditioned solver step counts to scale as $C_{\mathrm{cl}}\log N\log(1/\epsilon)$ and $C_{\mathrm{q}}\log N\log(1/\epsilon)$ for leading classical approaches and QSVT, respectively. Here, \(\epsilon\) is a specified solver tolerance. The cost per step is taken as $N$ for a classical matrix-vector product and $(\log N)^p$ for quantum block encoding, giving
\begin{equation}
T_{\mathrm{cl}}=O\!\left(C_{\mathrm{cl}}N\log N\log\frac{1}{\epsilon}\right),
\qquad
T_{\mathrm{q}}=O\!\left(C_{\mathrm{q}}(\log N)^{p}\log N\log\frac{1}{\epsilon}\right)
\end{equation}
where \(T_{\mathrm{cl}}\) is the total classical solver cost and \(T_{\mathrm{q}}\) the total quantum solver cost. Observe that, for the purpose of this approximate classical-quantum solver cost assessment, we assume that performing a classical scalar multiplication and applying a logical quantum \(T\) gate have equivalent execution times. As discussed in Section~\ref{sec:exc_time_q_vs_cl}, substantial advances in quantum hardware are still required to realize execution efficiencies comparable to those of classical hardware.

We take $C_{\mathrm{cl}}$ to be approximately independent of permeability contrast, while $C_{\mathrm{q}}\propto \sqrt{a_{\max}/a_{\min}}$ captures the contrast dependent quantum overhead arising from increased conditioning. Importantly, high performance preconditioned classical solvers are robust to coefficient contrast, whereas the heterogeneous preconditioned half operator \(+\) QSVT algorithm considered here is not. Figure \ref{fig:classical_vs_quantum_cost} illustrates the total solver cost for $C_{\mathrm{cl}}=O(1)$, $C_{\mathrm{q}}=O(\sqrt{a_{\max}/a_{\min}})$ for \(a_{\max}/a_{\min}=1.22\times10^1,1.22\times10^3,1.22\times10^6\) and $p=2$ where \(\epsilon_{\mathrm{solver}}=\epsilon_{\mathrm{mesh}}\). Refer to Section \ref{sec:qrc_wall_clock} for details regarding estimated BPX frame preconditioning block encoding gate counts which scale as \((\log N)^p\). Defining $C=C_{\mathrm{q}}/C_{\mathrm{cl}}$, the crossover points marked by circles satisfy
\begin{equation}
N^*=C(\log N^*)^p
\qquad \implies \quad
N^*\sim C(\log C)^p.
\end{equation}

As the permeability contrast increases, the quantum cost curves shift upward and the crossover moves to progressively larger $N$. The polylogarithmic quantum scaling is asymptotically favorable relative to the linear classical scaling. Nevertheless, large contrast dependent constant factors can substantially increase the system size needed for a practical quantum advantage.

\subsection{Conclusion}

Compared with state-of-the-art classical linear solvers (e.g., the conjugate gradient method) whose cost typically grows at least linearly with \(N\), the unconditioned QSVT scaling already offers a cubic improvement in the system size dependence, while the preconditioned QSVT scaling offers the stronger asymptotic advantage of logarithmic growth in \(N\).

At the same time, the moderate to high permeability contrast cases of six orders of magnitude or more confirm that beneficial mesh scaling alone is not sufficient for resource efficient QSVT solves of heterogeneous fractal fracture systems. The preconditioned half operator still contains a contrast dependent factor proportional to \(\sqrt{a_{\max}/a_{\min}}\), while the subnormalization of its block encoding carries no contrast dependence (Section \ref{sec:scalar_bounds}). This prefactor produces a preconditioned effective condition number \(\kappa_{\mathrm{eff,precond}}(U_{Y_F})\) which is extremely large (Equation \eqref{eqn:kappa_eff_precond}) when permeability contrasts span many orders of magnitude. This can govern the QSVT query complexity (Equation \eqref{eqn:qsvt_runtime}) giving rise to significant quantum resource requirements and circuit depths, even though the \(N\) dependence is logarithmic. The results therefore motivate two directions for future work. First, the investigation of coefficient aware quantum preconditioners is critical to reduce contrast dependence. Second, for such contrast robust preconditioners, more efficient block encodings are essential to reduce the subnormalization cost associated with the permeability coefficient.

\section*{Acknowledgments}
This work was supported by the U.S. Department of Energy through the Los Alamos National Laboratory, LA-UR-26-30546. Los Alamos National Laboratory is operated by Triad National Security, LLC, for the National Nuclear Security Administration of the U.S. Department of Energy (Contract No. 89233218CNA000001).

\section*{Use of generative AI}
ChatGPT (OpenAI) and Claude (Anthropic) were used to help prepare the manuscript and develop the code used to generate figures and numerical results. All results were verified by the authors.

\section*{Data and code availability}
The code and data supporting the findings of this study are available from the corresponding author on reasonable request.

\bibliographystyle{elsarticle-num-names} \bibliography{references}

\begin{thebibliography}{53}
\expandafter\ifx\csname natexlab\endcsname\relax\def\natexlab#1{#1}\fi
\providecommand{\url}[1]{\texttt{#1}}
\providecommand{\href}[2]{#2}
\providecommand{\path}[1]{#1}
\providecommand{\DOIprefix}{doi:}
\providecommand{\ArXivprefix}{arXiv:}
\providecommand{\URLprefix}{URL: }
\providecommand{\Pubmedprefix}{pmid:}
\providecommand{\doi}[1]{\href{http://dx.doi.org/#1}{\path{#1}}}
\providecommand{\Pubmed}[1]{\href{pmid:#1}{\path{#1}}}
\providecommand{\bibinfo}[2]{#2}
\ifx\xfnm\relax \def\xfnm[#1]{\unskip,\space#1}\fi
\bibitem[{Sweeney et~al.(2023)Sweeney, Hyman, O'Malley, Santos, Carey,
  Stauffer, and Viswanathan}]{SweeneyEtAl2023Multiscale}
\bibinfo{author}{M.~R. Sweeney}, \bibinfo{author}{J.~D. Hyman},
  \bibinfo{author}{D.~O'Malley}, \bibinfo{author}{J.~E. Santos},
  \bibinfo{author}{J.~W. Carey}, \bibinfo{author}{P.~H. Stauffer},
  \bibinfo{author}{H.~S. Viswanathan},
\newblock \bibinfo{title}{Characterizing the impacts of multi-scale
  heterogeneity on solute transport in fracture networks},
\newblock \bibinfo{journal}{Geophysical Research Letters} \bibinfo{volume}{50}
  (\bibinfo{year}{2023}) \bibinfo{pages}{e2023GL104958}.
  \DOIprefix\doi{10.1029/2023GL104958}.
\bibitem[{Maillot et~al.(2016)Maillot, Davy, Le~Goc, Darcel, and
  de~Dreuzy}]{MaillotEtAl2016}
\bibinfo{author}{J.~Maillot}, \bibinfo{author}{P.~Davy},
  \bibinfo{author}{R.~Le~Goc}, \bibinfo{author}{C.~Darcel},
  \bibinfo{author}{J.-R. de~Dreuzy},
\newblock \bibinfo{title}{Connectivity, permeability, and channeling in
  randomly distributed and kinematically defined discrete fracture network
  models},
\newblock \bibinfo{journal}{Water Resources Research} \bibinfo{volume}{52}
  (\bibinfo{year}{2016}) \bibinfo{pages}{8526--8545}.
  \DOIprefix\doi{10.1002/2016WR018973}.
\bibitem[{Andr{\'e}s et~al.(2024)Andr{\'e}s, Dentz, and
  Cueto-Felgueroso}]{AndresDentzCuetoFelgueroso2024}
\bibinfo{author}{S.~Andr{\'e}s}, \bibinfo{author}{M.~Dentz},
  \bibinfo{author}{L.~Cueto-Felgueroso},
\newblock \bibinfo{title}{Anomalous pressure diffusion and deformation in two-
  and three-dimensional heterogeneous fractured media},
\newblock \bibinfo{journal}{Water Resources Research} \bibinfo{volume}{60}
  (\bibinfo{year}{2024}) \bibinfo{pages}{e2023WR036529}.
  \DOIprefix\doi{10.1029/2023WR036529}.
\bibitem[{Morales et~al.(2026)Morales, Pira, Schleich, Koor, Costa, An,
  Aspuru-Guzik, Lin, Rebentrost, and Berry}]{MoralesEtAl2026QLS}
\bibinfo{author}{M.~E.~S. Morales}, \bibinfo{author}{L.~Pira},
  \bibinfo{author}{P.~Schleich}, \bibinfo{author}{K.~Koor},
  \bibinfo{author}{P.~C.~S. Costa}, \bibinfo{author}{D.~An},
  \bibinfo{author}{A.~Aspuru-Guzik}, \bibinfo{author}{L.~Lin},
  \bibinfo{author}{P.~Rebentrost}, \bibinfo{author}{D.~W. Berry},
\newblock \bibinfo{title}{Quantum linear system solvers: A survey of algorithms
  and applications},
\newblock \bibinfo{journal}{Reviews of Modern Physics} \bibinfo{volume}{98}
  (\bibinfo{year}{2026}) \bibinfo{pages}{025005}.
  \DOIprefix\doi{10.1103/x6gh-d8gh}.
\bibitem[{Leleux et~al.(2025)Leleux, Schwarz, K{\"u}hn, Kruse, and
  R{\"u}de}]{LeleuxEtAl2025Multigrid}
\bibinfo{author}{P.~Leleux}, \bibinfo{author}{C.~Schwarz},
  \bibinfo{author}{M.~J. K{\"u}hn}, \bibinfo{author}{C.~Kruse},
  \bibinfo{author}{U.~R{\"u}de},
\newblock \bibinfo{title}{Complexity analysis and scalability of a matrix-free
  extrapolated geometric multigrid solver for curvilinear coordinates
  representations from fusion plasma applications},
\newblock \bibinfo{journal}{Journal of Parallel and Distributed Computing}
  \bibinfo{volume}{205} (\bibinfo{year}{2025}) \bibinfo{pages}{105143}.
  \DOIprefix\doi{10.1016/j.jpdc.2025.105143}.
\bibitem[{Harrow et~al.(2009)Harrow, Hassidim, and
  Lloyd}]{HarrowHassidimLloyd2009}
\bibinfo{author}{A.~W. Harrow}, \bibinfo{author}{A.~Hassidim},
  \bibinfo{author}{S.~Lloyd},
\newblock \bibinfo{title}{Quantum algorithm for linear systems of equations},
\newblock \bibinfo{journal}{Physical Review Letters} \bibinfo{volume}{103}
  (\bibinfo{year}{2009}) \bibinfo{pages}{150502}.
  \DOIprefix\doi{10.1103/PhysRevLett.103.150502}.
\bibitem[{Henderson et~al.(2024)Henderson, Kath, Golden, Percus, and
  O'Malley}]{HendersonEtAl2024FinePrint}
\bibinfo{author}{J.~M. Henderson}, \bibinfo{author}{J.~Kath},
  \bibinfo{author}{J.~K. Golden}, \bibinfo{author}{A.~G. Percus},
  \bibinfo{author}{D.~O'Malley},
\newblock \bibinfo{title}{Addressing quantum's ``fine print'' with efficient
  state preparation and information extraction for quantum algorithms and
  geologic fracture networks},
\newblock \bibinfo{journal}{Scientific Reports} \bibinfo{volume}{14}
  (\bibinfo{year}{2024}) \bibinfo{pages}{3592}.
  \DOIprefix\doi{10.1038/s41598-024-52759-0}.
\bibitem[{Childs et~al.(2017)Childs, Kothari, and
  Somma}]{ChildsKothariSomma2017}
\bibinfo{author}{A.~M. Childs}, \bibinfo{author}{R.~Kothari},
  \bibinfo{author}{R.~D. Somma},
\newblock \bibinfo{title}{Quantum algorithm for systems of linear equations
  with exponentially improved dependence on precision},
\newblock \bibinfo{journal}{SIAM Journal on Computing} \bibinfo{volume}{46}
  (\bibinfo{year}{2017}) \bibinfo{pages}{1920--1950}.
  \DOIprefix\doi{10.1137/16M1087072}.
\bibitem[{Montanaro and Pallister(2016)}]{MontanaroPallister2016}
\bibinfo{author}{A.~Montanaro}, \bibinfo{author}{S.~Pallister},
\newblock \bibinfo{title}{Quantum algorithms and the finite element method},
\newblock \bibinfo{journal}{Physical Review A} \bibinfo{volume}{93}
  (\bibinfo{year}{2016}) \bibinfo{pages}{032324}.
  \DOIprefix\doi{10.1103/PhysRevA.93.032324}.
\bibitem[{Pechan et~al.(2026)Pechan, Golden, and
  O'Malley}]{Pechan2026BlockEncoding}
\bibinfo{author}{A.~Pechan}, \bibinfo{author}{J.~Golden},
  \bibinfo{author}{D.~O'Malley},
\newblock \bibinfo{title}{Block encoding of the three-dimensional heterogeneous
  {P}oisson equation with application to fracture flow},
\newblock \bibinfo{journal}{Physical Review Applied} \bibinfo{volume}{25}
  (\bibinfo{year}{2026}) \bibinfo{pages}{044038}. \URLprefix
  \url{https://doi.org/10.1103/mx5c-8vqk}. \DOIprefix\doi{10.1103/mx5c-8vqk}.
\bibitem[{Lapworth and S{\"u}nderhauf(2025)}]{LapworthSunderhauf2025}
\bibinfo{author}{L.~Lapworth}, \bibinfo{author}{C.~S{\"u}nderhauf},
\newblock \bibinfo{title}{Preconditioned block encodings for quantum linear
  systems},
\newblock \bibinfo{journal}{Quantum Science and Technology}
  \bibinfo{volume}{10} (\bibinfo{year}{2025}) \bibinfo{pages}{045064}.
  \DOIprefix\doi{10.1088/2058-9565/ae0f4b}.
\bibitem[{Deiml and Peterseim(2026)}]{DeimlPeterseim2024QuantumFEM}
\bibinfo{author}{M.~Deiml}, \bibinfo{author}{D.~Peterseim},
\newblock \bibinfo{title}{Quantum realization of the finite element method},
\newblock \bibinfo{journal}{Mathematics of Computation} \bibinfo{volume}{95}
  (\bibinfo{year}{2026}) \bibinfo{pages}{2637--2668}.
  \DOIprefix\doi{10.1090/mcom/4137}, \bibinfo{note}{published online 14 August
  2025. Preprint: arXiv:2403.19512}.
\bibitem[{Viswanathan et~al.(2022)Viswanathan, Ajo-Franklin, Birkholzer, Carey,
  Guglielmi, Hyman, Karra, Pyrak-Nolte, Rajaram, Srinivasan, and
  Tartakovsky}]{ViswanathanEtAl2022}
\bibinfo{author}{H.~S. Viswanathan}, \bibinfo{author}{J.~Ajo-Franklin},
  \bibinfo{author}{J.~T. Birkholzer}, \bibinfo{author}{J.~W. Carey},
  \bibinfo{author}{Y.~Guglielmi}, \bibinfo{author}{J.~D. Hyman},
  \bibinfo{author}{S.~Karra}, \bibinfo{author}{L.~J. Pyrak-Nolte},
  \bibinfo{author}{H.~Rajaram}, \bibinfo{author}{G.~Srinivasan},
  \bibinfo{author}{D.~M. Tartakovsky},
\newblock \bibinfo{title}{From fluid flow to coupled processes in fractured
  rock: Recent advances and new frontiers},
\newblock \bibinfo{journal}{Reviews of Geophysics} \bibinfo{volume}{60}
  (\bibinfo{year}{2022}) \bibinfo{pages}{e2021RG000744}.
  \DOIprefix\doi{10.1029/2021RG000744}.
\bibitem[{Pachalieva et~al.(2023)Pachalieva, Sweeney, Viswanathan, Stein,
  Leone, and Hyman}]{PachalievaEtAl2023}
\bibinfo{author}{A.~A. Pachalieva}, \bibinfo{author}{M.~R. Sweeney},
  \bibinfo{author}{H.~Viswanathan}, \bibinfo{author}{E.~Stein},
  \bibinfo{author}{R.~Leone}, \bibinfo{author}{J.~D. Hyman},
\newblock \bibinfo{title}{Impact of artificial topological changes on flow and
  transport through fractured media due to mesh resolution},
\newblock \bibinfo{journal}{Computational Geosciences} \bibinfo{volume}{27}
  (\bibinfo{year}{2023}) \bibinfo{pages}{1145--1163}.
  \DOIprefix\doi{10.1007/s10596-023-10253-y}.
\bibitem[{Wellman et~al.(2009)Wellman, Shapiro, and
  Hill}]{WellmanShapiroHill2009}
\bibinfo{author}{T.~P. Wellman}, \bibinfo{author}{A.~M. Shapiro},
  \bibinfo{author}{M.~C. Hill},
\newblock \bibinfo{title}{Effects of simplifying fracture network
  representation on inert chemical migration in fracture-controlled aquifers},
\newblock \bibinfo{journal}{Water Resources Research} \bibinfo{volume}{45}
  (\bibinfo{year}{2009}) \bibinfo{pages}{W01416}.
  \DOIprefix\doi{10.1029/2008WR007025}.
\bibitem[{Gily{\'e}n et~al.(2019)Gily{\'e}n, Su, Low, and
  Wiebe}]{GilyenSuLowWiebe2019}
\bibinfo{author}{A.~Gily{\'e}n}, \bibinfo{author}{Y.~Su},
  \bibinfo{author}{G.~H. Low}, \bibinfo{author}{N.~Wiebe},
\newblock \bibinfo{title}{Quantum singular value transformation and beyond:
  Exponential improvements for quantum matrix arithmetics},
\newblock in: \bibinfo{booktitle}{Proceedings of the 51st Annual ACM SIGACT
  Symposium on Theory of Computing}, STOC '19, \bibinfo{publisher}{Association
  for Computing Machinery}, \bibinfo{year}{2019}, pp.
  \bibinfo{pages}{193--204}. \DOIprefix\doi{10.1145/3313276.3316366}.
\bibitem[{Li and Lu(2020)}]{LiLu2020ConditionNumbers}
\bibinfo{author}{H.~Li}, \bibinfo{author}{X.~Lu},
\newblock \bibinfo{title}{Condition numbers of finite element methods on a
  class of anisotropic meshes},
\newblock \bibinfo{journal}{Applied Numerical Mathematics}
  \bibinfo{volume}{158} (\bibinfo{year}{2020}) \bibinfo{pages}{22--43}.
  \DOIprefix\doi{10.1016/j.apnum.2020.07.018}.
\bibitem[{Golden et~al.(2022)Golden, O'Malley, and
  Viswanathan}]{GoldenOMalleyViswanathan2022}
\bibinfo{author}{J.~Golden}, \bibinfo{author}{D.~O'Malley},
  \bibinfo{author}{H.~Viswanathan},
\newblock \bibinfo{title}{Quantum computing and preconditioners for
  hydrological linear systems},
\newblock \bibinfo{journal}{Scientific Reports} \bibinfo{volume}{12}
  (\bibinfo{year}{2022}) \bibinfo{pages}{22285}.
  \DOIprefix\doi{10.1038/s41598-022-25727-9}.
\bibitem[{Orsucci and Dunjko(2021)}]{OrsucciDunjko2021}
\bibinfo{author}{D.~Orsucci}, \bibinfo{author}{V.~Dunjko},
\newblock \bibinfo{title}{On solving classes of positive-definite quantum
  linear systems with quadratically improved runtime in the condition number},
\newblock \bibinfo{journal}{Quantum} \bibinfo{volume}{5} (\bibinfo{year}{2021})
  \bibinfo{pages}{573}. \DOIprefix\doi{10.22331/q-2021-11-08-573}.
\bibitem[{Evans(2010)}]{Evans2010PDE}
\bibinfo{author}{L.~C. Evans}, \bibinfo{title}{Partial Differential Equations},
  volume~\bibinfo{volume}{19} of \textit{\bibinfo{series}{Graduate Studies in
  Mathematics}}, \bibinfo{edition}{2} ed., \bibinfo{publisher}{American
  Mathematical Society}, \bibinfo{address}{Providence, RI},
  \bibinfo{year}{2010}. \DOIprefix\doi{10.1090/gsm/019}.
\bibitem[{Kuzmin et~al.(2009)Kuzmin, Shashkov, and
  Svyatskiy}]{KuzminShashkovSvyatskiy2009}
\bibinfo{author}{D.~Kuzmin}, \bibinfo{author}{M.~J. Shashkov},
  \bibinfo{author}{D.~Svyatskiy},
\newblock \bibinfo{title}{A constrained finite element method satisfying the
  discrete maximum principle for anisotropic diffusion problems},
\newblock \bibinfo{journal}{Journal of Computational Physics}
  \bibinfo{volume}{228} (\bibinfo{year}{2009}) \bibinfo{pages}{3448--3463}.
  \DOIprefix\doi{10.1016/j.jcp.2009.01.031}.
\bibitem[{Higham(2008)}]{Higham2008Functions}
\bibinfo{author}{N.~J. Higham}, \bibinfo{title}{Functions of Matrices: Theory
  and Computation}, \bibinfo{publisher}{Society for Industrial and Applied
  Mathematics}, \bibinfo{address}{Philadelphia, PA}, \bibinfo{year}{2008}.
  \DOIprefix\doi{10.1137/1.9780898717778}.
\bibitem[{Lykkegaard and Dodwell(2022)}]{LykkegaardDodwell2022}
\bibinfo{author}{M.~B. Lykkegaard}, \bibinfo{author}{T.~J. Dodwell},
\newblock \bibinfo{title}{Where to drill next? a dual-weighted approach to
  adaptive optimal design of groundwater surveys},
\newblock \bibinfo{journal}{Advances in Water Resources} \bibinfo{volume}{164}
  (\bibinfo{year}{2022}) \bibinfo{pages}{104219}.
  \DOIprefix\doi{10.1016/j.advwatres.2022.104219}.
\bibitem[{Camps et~al.(2024)Camps, Lin, Van~Beeumen, and
  Yang}]{CampsLinVanBeeumenYang2024}
\bibinfo{author}{D.~Camps}, \bibinfo{author}{L.~Lin},
  \bibinfo{author}{R.~Van~Beeumen}, \bibinfo{author}{C.~Yang},
\newblock \bibinfo{title}{Explicit quantum circuits for block encodings of
  certain sparse matrices},
\newblock \bibinfo{journal}{SIAM Journal on Matrix Analysis and Applications}
  \bibinfo{volume}{45} (\bibinfo{year}{2024}) \bibinfo{pages}{801--827}.
  \DOIprefix\doi{10.1137/22M1484298}.
\bibitem[{Horn and Johnson(2013)}]{HornJohnson2013MatrixAnalysis}
\bibinfo{author}{R.~A. Horn}, \bibinfo{author}{C.~R. Johnson},
  \bibinfo{title}{Matrix Analysis}, \bibinfo{edition}{2} ed.,
  \bibinfo{publisher}{Cambridge University Press},
  \bibinfo{address}{Cambridge}, \bibinfo{year}{2013}.
  \DOIprefix\doi{10.1017/CBO9781139020411}.
\bibitem[{Elman et~al.(2014)Elman, Silvester, and
  Wathen}]{ElmanSilvesterWathen2014}
\bibinfo{author}{H.~C. Elman}, \bibinfo{author}{D.~J. Silvester},
  \bibinfo{author}{A.~J. Wathen}, \bibinfo{title}{Finite Elements and Fast
  Iterative Solvers: with Applications in Incompressible Fluid Dynamics},
  \bibinfo{edition}{2} ed., \bibinfo{publisher}{Oxford University Press},
  \bibinfo{address}{Oxford}, \bibinfo{year}{2014}.
  \DOIprefix\doi{10.1093/acprof:oso/9780199678792.001.0001}.
\bibitem[{Gilbarg and Trudinger(2001)}]{GilbargTrudinger2001}
\bibinfo{author}{D.~Gilbarg}, \bibinfo{author}{N.~S. Trudinger},
  \bibinfo{title}{Elliptic Partial Differential Equations of Second Order},
  Classics in Mathematics, \bibinfo{edition}{2} ed.,
  \bibinfo{publisher}{Springer}, \bibinfo{address}{Berlin, Heidelberg},
  \bibinfo{year}{2001}. \DOIprefix\doi{10.1007/978-3-642-61798-0}.
\bibitem[{Bachmayr and Kazeev(2020)}]{BachmayrKazeev2020}
\bibinfo{author}{M.~Bachmayr}, \bibinfo{author}{V.~Kazeev},
\newblock \bibinfo{title}{Stability of low-rank tensor representations and
  structured multilevel preconditioning for elliptic pdes},
\newblock \bibinfo{journal}{Foundations of Computational Mathematics}
  \bibinfo{volume}{20} (\bibinfo{year}{2020}) \bibinfo{pages}{1175--1236}.
  \DOIprefix\doi{10.1007/s10208-020-09446-z}.
\bibitem[{Bracco et~al.(2021)Bracco, Cho, Giannelli, and
  V{\'a}zquez}]{BraccoChoGiannelliVazquez2021}
\bibinfo{author}{C.~Bracco}, \bibinfo{author}{D.~Cho},
  \bibinfo{author}{C.~Giannelli}, \bibinfo{author}{R.~V{\'a}zquez},
\newblock \bibinfo{title}{Bpx preconditioners for isogeometric analysis using
  (truncated) hierarchical b-splines},
\newblock \bibinfo{journal}{Computer Methods in Applied Mechanics and
  Engineering} \bibinfo{volume}{379} (\bibinfo{year}{2021})
  \bibinfo{pages}{113742}. \DOIprefix\doi{10.1016/j.cma.2021.113742}.
\bibitem[{Jung et~al.(2002)Jung, Nicaise, and Tabka}]{JungNicaiseTabka2002}
\bibinfo{author}{M.~Jung}, \bibinfo{author}{S.~Nicaise},
  \bibinfo{author}{J.~Tabka},
\newblock \bibinfo{title}{Some multilevel methods on graded meshes},
\newblock \bibinfo{journal}{Journal of Computational and Applied Mathematics}
  \bibinfo{volume}{138} (\bibinfo{year}{2002}) \bibinfo{pages}{151--171}.
  \DOIprefix\doi{10.1016/S0377-0427(01)00354-5}.
\bibitem[{Xu and Zhu(2008)}]{XuZhu2008}
\bibinfo{author}{J.~Xu}, \bibinfo{author}{Y.~Zhu},
\newblock \bibinfo{title}{Uniform convergent multigrid methods for elliptic
  problems with strongly discontinuous coefficients},
\newblock \bibinfo{journal}{Mathematical Models and Methods in Applied
  Sciences} \bibinfo{volume}{18} (\bibinfo{year}{2008})
  \bibinfo{pages}{77--105}. \DOIprefix\doi{10.1142/S0218202508002619}.
\bibitem[{Martyn et~al.(2021)Martyn, Rossi, Tan, and
  Chuang}]{MartynRossiTanChuang2021}
\bibinfo{author}{J.~M. Martyn}, \bibinfo{author}{Z.~M. Rossi},
  \bibinfo{author}{A.~K. Tan}, \bibinfo{author}{I.~L. Chuang},
\newblock \bibinfo{title}{Grand unification of quantum algorithms},
\newblock \bibinfo{journal}{PRX Quantum} \bibinfo{volume}{2}
  (\bibinfo{year}{2021}) \bibinfo{pages}{040203}.
  \DOIprefix\doi{10.1103/PRXQuantum.2.040203}.
\bibitem[{Golden et~al.(2022)Golden, O'Malley, and
  Viswanathan}]{golden2022quantum}
\bibinfo{author}{J.~Golden}, \bibinfo{author}{D.~O'Malley},
  \bibinfo{author}{H.~Viswanathan},
\newblock \bibinfo{title}{Quantum computing and preconditioners for
  hydrological linear systems},
\newblock \bibinfo{journal}{Scientific Reports} \bibinfo{volume}{12}
  (\bibinfo{year}{2022}) \bibinfo{pages}{22285}. \URLprefix
  \url{https://doi.org/10.1038/s41598-022-25727-9}.
  \DOIprefix\doi{10.1038/s41598-022-25727-9}.
\bibitem[{Bramble et~al.(1990)Bramble, Pasciak, and Xu}]{BramblePasciakXu1990}
\bibinfo{author}{J.~H. Bramble}, \bibinfo{author}{J.~E. Pasciak},
  \bibinfo{author}{J.~Xu},
\newblock \bibinfo{title}{Parallel multilevel preconditioners},
\newblock \bibinfo{journal}{Mathematics of Computation} \bibinfo{volume}{55}
  (\bibinfo{year}{1990}) \bibinfo{pages}{1--22}.
  \DOIprefix\doi{10.1090/S0025-5718-1990-1023042-6}.
\bibitem[{Preskill(2018)}]{Preskill2018NISQ}
\bibinfo{author}{J.~Preskill},
\newblock \bibinfo{title}{Quantum computing in the {NISQ} era and beyond},
\newblock \bibinfo{journal}{Quantum} \bibinfo{volume}{2} (\bibinfo{year}{2018})
  \bibinfo{pages}{79}. \DOIprefix\doi{10.22331/q-2018-08-06-79}.
\bibitem[{O'Malley et~al.(2023)O'Malley, Greer, Pachalieva, Hao, Harp, and
  Vesselinov}]{OMalley2023DPFEHM}
\bibinfo{author}{D.~O'Malley}, \bibinfo{author}{S.~Y. Greer},
  \bibinfo{author}{A.~Pachalieva}, \bibinfo{author}{W.~Hao},
  \bibinfo{author}{D.~Harp}, \bibinfo{author}{V.~V. Vesselinov},
\newblock \bibinfo{title}{{DPFEHM}: A differentiable subsurface physics
  simulator},
\newblock \bibinfo{journal}{Journal of Open Source Software}
  \bibinfo{volume}{8} (\bibinfo{year}{2023}) \bibinfo{pages}{4560}.
  \DOIprefix\doi{10.21105/joss.04560}.
\bibitem[{Hyman et~al.(2016)Hyman, Aldrich, Viswanathan, Makedonska, and
  Karra}]{Hyman2016FractureSizeTransmissivity}
\bibinfo{author}{J.~D. Hyman}, \bibinfo{author}{G.~Aldrich},
  \bibinfo{author}{H.~Viswanathan}, \bibinfo{author}{N.~Makedonska},
  \bibinfo{author}{S.~Karra},
\newblock \bibinfo{title}{Fracture size and transmissivity correlations:
  Implications for transport simulations in sparse three-dimensional discrete
  fracture networks following a truncated power law distribution of fracture
  size},
\newblock \bibinfo{journal}{Water Resources Research} \bibinfo{volume}{52}
  (\bibinfo{year}{2016}) \bibinfo{pages}{6472--6489}.
  \DOIprefix\doi{10.1002/2016WR018806}.
\bibitem[{de~Dreuzy et~al.(2001)de~Dreuzy, Davy, and
  Bour}]{deDreuzyDavyBour2001}
\bibinfo{author}{J.-R. de~Dreuzy}, \bibinfo{author}{P.~Davy},
  \bibinfo{author}{O.~Bour},
\newblock \bibinfo{title}{Hydraulic properties of two-dimensional random
  fracture networks following a power law length distribution: 1. effective
  connectivity},
\newblock \bibinfo{journal}{Water Resources Research} \bibinfo{volume}{37}
  (\bibinfo{year}{2001}) \bibinfo{pages}{2065--2078}.
  \DOIprefix\doi{10.1029/2001WR900011}.
\bibitem[{Trefethen and Bau(1997)}]{TrefethenBau1997}
\bibinfo{author}{L.~N. Trefethen}, \bibinfo{author}{I.~Bau, David},
  \bibinfo{title}{Numerical Linear Algebra}, \bibinfo{publisher}{Society for
  Industrial and Applied Mathematics}, \bibinfo{address}{Philadelphia, PA},
  \bibinfo{year}{1997}. \DOIprefix\doi{10.1137/1.9780898719574}.
\bibitem[{Javadi-Abhari et~al.(2024)Javadi-Abhari, Treinish, Krsulich, Wood,
  Lishman, Gacon, Martiel, Nation, Bishop, Cross, Johnson, and
  Gambetta}]{JavadiAbhariEtAl2024Qiskit}
\bibinfo{author}{A.~Javadi-Abhari}, \bibinfo{author}{M.~Treinish},
  \bibinfo{author}{K.~Krsulich}, \bibinfo{author}{C.~J. Wood},
  \bibinfo{author}{J.~Lishman}, \bibinfo{author}{J.~Gacon},
  \bibinfo{author}{S.~Martiel}, \bibinfo{author}{P.~D. Nation},
  \bibinfo{author}{L.~S. Bishop}, \bibinfo{author}{A.~W. Cross},
  \bibinfo{author}{B.~R. Johnson}, \bibinfo{author}{J.~M. Gambetta},
  \bibinfo{title}{Quantum computing with qiskit}, \bibinfo{year}{2024}.
  \DOIprefix\doi{10.48550/arXiv.2405.08810}.
  \href{http://arxiv.org/abs/2405.08810}{{\tt arXiv:2405.08810}}.
\bibitem[{Yan et~al.(2025)Yan, Du, Chen, and Ma}]{YanEtAl2025Noisy}
\bibinfo{author}{Y.~Yan}, \bibinfo{author}{Z.~Du}, \bibinfo{author}{J.~Chen},
  \bibinfo{author}{X.~Ma},
\newblock \bibinfo{title}{Limitations of noisy quantum devices in computing and
  entangling power},
\newblock \bibinfo{journal}{npj Quantum Information} \bibinfo{volume}{11}
  (\bibinfo{year}{2025}) \bibinfo{pages}{188}.
  \DOIprefix\doi{10.1038/s41534-025-01136-4}.
\bibitem[{{IBM Quantum}(2025)}]{IBMQuantumRoadmap2025}
\bibinfo{author}{{IBM Quantum}}, \bibinfo{title}{2025 development \& innovation
  roadmap}, \bibinfo{year}{2025}.
\bibitem[{Hughes et~al.(2025)Hughes, Srinivas, L{\"o}schnauer, Knaack, Matt,
  Ballance, Malinowski, Harty, and Sutherland}]{Hughes2025TrappedIonGates}
\bibinfo{author}{A.~C. Hughes}, \bibinfo{author}{R.~Srinivas},
  \bibinfo{author}{C.~M. L{\"o}schnauer}, \bibinfo{author}{H.~M. Knaack},
  \bibinfo{author}{R.~Matt}, \bibinfo{author}{C.~J. Ballance},
  \bibinfo{author}{M.~Malinowski}, \bibinfo{author}{T.~P. Harty},
  \bibinfo{author}{R.~T. Sutherland},
\newblock \bibinfo{title}{Trapped-ion two-qubit gates with {$>99.99\%$}
  fidelity without ground-state cooling},
\newblock \bibinfo{journal}{arXiv preprint arXiv:2510.17286}
  (\bibinfo{year}{2025}). \DOIprefix\doi{10.48550/arXiv.2510.17286}.
  \href{http://arxiv.org/abs/2510.17286}{{\tt arXiv:2510.17286}}.
\bibitem[{Ransford et~al.(2025)Ransford, Allman, Arkinstall, Campora, Cooper,
  Delaney, Dreiling, Estey, Figgatt, Hall, Husain, Isanaka, Kennedy,
  Kotibhaskar, Madjarov, Mayer, Milne, Park, Reed
  et~al.}]{QuantinuumHelios2025}
\bibinfo{author}{A.~Ransford}, \bibinfo{author}{M.~S. Allman},
  \bibinfo{author}{J.~Arkinstall}, \bibinfo{author}{I.~Campora, J.~P.},
  \bibinfo{author}{S.~F. Cooper}, \bibinfo{author}{R.~D. Delaney},
  \bibinfo{author}{J.~M. Dreiling}, \bibinfo{author}{B.~Estey},
  \bibinfo{author}{C.~Figgatt}, \bibinfo{author}{A.~Hall},
  \bibinfo{author}{A.~A. Husain}, \bibinfo{author}{A.~Isanaka},
  \bibinfo{author}{C.~J. Kennedy}, \bibinfo{author}{N.~Kotibhaskar},
  \bibinfo{author}{I.~S. Madjarov}, \bibinfo{author}{K.~Mayer},
  \bibinfo{author}{A.~R. Milne}, \bibinfo{author}{A.~J. Park},
  \bibinfo{author}{A.~P. Reed}, et~al.,
\newblock \bibinfo{title}{Helios: A 98-qubit trapped-ion quantum computer},
\newblock \bibinfo{journal}{arXiv preprint arXiv:2511.05465}
  (\bibinfo{year}{2025}). \DOIprefix\doi{10.48550/arXiv.2511.05465}.
  \href{http://arxiv.org/abs/2511.05465}{{\tt arXiv:2511.05465}}.
\bibitem[{Mallik et~al.(2020)Mallik, Vohral{\'i}k, and
  Yousef}]{MallikVohralikYousef2020}
\bibinfo{author}{G.~Mallik}, \bibinfo{author}{M.~Vohral{\'i}k},
  \bibinfo{author}{S.~Yousef},
\newblock \bibinfo{title}{Goal-oriented a posteriori error estimation for
  conforming and nonconforming approximations with inexact solvers},
\newblock \bibinfo{journal}{Journal of Computational and Applied Mathematics}
  \bibinfo{volume}{366} (\bibinfo{year}{2020}) \bibinfo{pages}{112367}.
  \DOIprefix\doi{10.1016/j.cam.2019.112367}.
\bibitem[{Kath et~al.(2025)Kath, Golden, Percus, and
  O'Malley}]{KathEtAl2025PredictingFlow}
\bibinfo{author}{J.~Kath}, \bibinfo{author}{J.~K. Golden},
  \bibinfo{author}{A.~G. Percus}, \bibinfo{author}{D.~O'Malley},
\newblock \bibinfo{title}{Predicting flow in fracture networks with quantum
  algorithms},
\newblock \bibinfo{journal}{Water Resources Research} \bibinfo{volume}{61}
  (\bibinfo{year}{2025}) \bibinfo{pages}{e2024WR039784}.
  \DOIprefix\doi{10.1029/2024WR039784}.
\bibitem[{Brassard et~al.(2002)Brassard, H{\o}yer, Mosca, and
  Tapp}]{Brassard2002AmplitudeEstimation}
\bibinfo{author}{G.~Brassard}, \bibinfo{author}{P.~H{\o}yer},
  \bibinfo{author}{M.~Mosca}, \bibinfo{author}{A.~Tapp},
\newblock \bibinfo{title}{Quantum amplitude amplification and estimation},
\newblock in: \bibinfo{booktitle}{Quantum Computation and Quantum Information:
  A Millennium Volume}, volume \bibinfo{volume}{305} of
  \textit{\bibinfo{series}{Contemporary Mathematics}},
  \bibinfo{publisher}{American Mathematical Society}, \bibinfo{year}{2002}, pp.
  \bibinfo{pages}{53--74}. \DOIprefix\doi{10.1090/conm/305/05215}.
  \href{http://arxiv.org/abs/quant-ph/0005055}{{\tt arXiv:quant-ph/0005055}}.
\bibitem[{Montanaro(2015)}]{Montanaro2015QuantumSpeedup}
\bibinfo{author}{A.~Montanaro},
\newblock \bibinfo{title}{Quantum speedup of {Monte Carlo} methods},
\newblock \bibinfo{journal}{Proceedings of the Royal Society A: Mathematical,
  Physical and Engineering Sciences} \bibinfo{volume}{471}
  (\bibinfo{year}{2015}) \bibinfo{pages}{20150301}.
  \DOIprefix\doi{10.1098/rspa.2015.0301}.
  \href{http://arxiv.org/abs/1504.06987}{{\tt arXiv:1504.06987}}.
\bibitem[{Ni et~al.(2025)Ni, Sarkar, Ying, and
  Lin}]{NiSarkarYingLin2025InverseNLFFT}
\bibinfo{author}{H.~Ni}, \bibinfo{author}{R.~Sarkar},
  \bibinfo{author}{L.~Ying}, \bibinfo{author}{L.~Lin},
\newblock \bibinfo{title}{Inverse nonlinear fast {F}ourier transform on {SU(2)}
  with applications to quantum signal processing},
\newblock \bibinfo{journal}{arXiv preprint arXiv:2505.12615}
  (\bibinfo{year}{2025}). \URLprefix \url{https://arxiv.org/abs/2505.12615}.
  \DOIprefix\doi{10.48550/arXiv.2505.12615}.
\bibitem[{{Google Quantum AI and Collaborators}(2025)}]{GoogleQAI2025QEC}
\bibinfo{author}{{Google Quantum AI and Collaborators}},
\newblock \bibinfo{title}{Quantum error correction below the surface code
  threshold},
\newblock \bibinfo{journal}{Nature} \bibinfo{volume}{638}
  (\bibinfo{year}{2025}) \bibinfo{pages}{920--926}.
  \DOIprefix\doi{10.1038/s41586-024-08449-y}.
\bibitem[{Sales~Rodriguez et~al.(2025)Sales~Rodriguez, Robinson, Jepsen
  et~al.}]{SalesRodriguez2025MagicState}
\bibinfo{author}{P.~Sales~Rodriguez}, \bibinfo{author}{J.~M. Robinson},
  \bibinfo{author}{P.~N. Jepsen}, et~al.,
\newblock \bibinfo{title}{Experimental demonstration of logical magic state
  distillation},
\newblock \bibinfo{journal}{Nature} \bibinfo{volume}{645}
  (\bibinfo{year}{2025}) \bibinfo{pages}{620--625}.
  \DOIprefix\doi{10.1038/s41586-025-09367-3}.
\bibitem[{Zhou et~al.(2025)Zhou, Cain, and Lukin}]{ZhouCainLukin2025}
\bibinfo{author}{H.~Zhou}, \bibinfo{author}{M.~Cain}, \bibinfo{author}{M.~D.
  Lukin},
\newblock \bibinfo{title}{Opportunities in full-stack design of low-overhead
  fault-tolerant quantum computation},
\newblock \bibinfo{journal}{Nature Computational Science} \bibinfo{volume}{5}
  (\bibinfo{year}{2025}) \bibinfo{pages}{1110--1119}.
  \DOIprefix\doi{10.1038/s43588-025-00895-6}.
\bibitem[{Elenewski et~al.(2026)Elenewski, Camara, and
  Kalev}]{Elenewski2026NMR}
\bibinfo{author}{J.~E. Elenewski}, \bibinfo{author}{C.~M. Camara},
  \bibinfo{author}{A.~Kalev},
\newblock \bibinfo{title}{Prospects for {NMR} spectral prediction on
  fault-tolerant quantum computers},
\newblock \bibinfo{journal}{Physical Review Research} \bibinfo{volume}{8}
  (\bibinfo{year}{2026}) \bibinfo{pages}{013315}.
  \DOIprefix\doi{10.1103/km66-ltpl}.

\end{thebibliography}

\end{document}